\documentclass[11pt]{article}

\usepackage[utf8]{inputenc}
\usepackage[T1]{fontenc}
\usepackage{amsmath,amssymb}
\usepackage{graphicx}
\usepackage{booktabs}
\usepackage[margin=1in]{geometry}
\usepackage[hidelinks]{hyperref}
\usepackage{xcolor}

\graphicspath{{figures/}}

\title{\textbf{Homicides, Labor Markets, and Climate Shocks in Ecuador, 2018--2026: \\ Inferential Evidence from a Province--Month Panel}}

\author{%
  Jordan Villon\thanks{All data are official (INEC, Ministerio del Interior, IGM/CONALI, OECO/PADF). Full replication code and data processing at \url{https://github.com/jordanvt18/ec-empleo-crimen}. This is a preprint and has not been peer reviewed. Comments welcome.} \\
  \small Ecuadorian Provincial Evidence Project}
\date{December 26, 2026}

\begin{document}

\maketitle

\begin{abstract}
Ecuador experienced one of the fastest escalations of lethal violence in contemporary Latin America: intentional homicides rose from 996 in 2018 to 9,283 in 2025 (about 51 per 100,000 inhabitants), and 5,676 further victims were recorded between January and August 2026. This paper provides inferential evidence on the role of labor market conditions in that wave. We combine incident-level DINASED homicide records, INEC population projections and labor force microdata, and the Oceanic Ni\~no Index in a balanced panel of 24 provinces over 104 months (2018M1--2026M8), which contains 31 El Ni\~no months across four episodes, 14 of them with the ONI at or above +1.0\,$^{\circ}$C. The primary design treats El Ni\~no episodes as exogenous shocks to agricultural income. Difference-in-differences estimates with province and month fixed effects indicate that El Ni\~no months are associated with small increases in homicide rates in provinces whose agricultural employment share is one standard deviation above the mean -- 0.036 log points (SE 0.016; 95\% confidence interval 0.003 to 0.070; wild cluster bootstrap p = 0.040; randomization-inference p = 0.0655), with pre-onset coefficients jointly indistinguishable from zero in the balanced event-study window (p = 0.279), although the full-window joint test rejects (p < 0.001). In Poisson estimates, point estimates are larger for rural incidents and for young male victims, although the differences between groups are not statistically significant, and provincial rates show little spatial autocorrelation. The estimate is small next to a nine-fold increase and statistically fragile: it weakens with province-specific trends (p = 0.051), is not significant without the onset months of 2026 (p = 0.156) or when episodes are dated two months later (p = 0.117), and the calendar-rotation test is borderline (two-sided p = 0.096). An event study around the January 2024 "internal armed conflict" decree detects no significant differential change for provinces with weaker labor markets and is unchanged when El Ni\~no exposure is controlled for; a synthetic control for Esmeraldas is suggestive only; and cross-sectional associations between labor indicators and homicides are weak and unstable across survey periods. Labor-income shocks are therefore associated, at most, with small increases in lethal violence and cannot account for Ecuador's homicide wave, which points to organized crime, illicit markets, and state capacity. Because a strong El Ni\~no episode has been underway since May 2026, the closing months of 2026 cannot be interpreted without an explicit adjustment for climate conditions.

\end{abstract}

\smallskip

\medskip

\section{Introduction}
Ecuador has experienced an unprecedented explosion of lethal violence. Intentional homicides recorded by the national police registry rose from 996 in 2018 to 9,283 in 2025 -- a nine-fold increase and a national rate of approximately 51 per 100,000 inhabitants -- and 5,676 more victims were recorded in the first eight months of 2026, 6.4\% fewer than in the same months of 2025 (DINASED, Ministry of the Interior). The escalation accelerated abruptly from 2,495 homicides in 2021 to 8,247 in 2023, plateauing at historically high levels in 2024--2025. The surge coincided with Ecuador's consolidation as a transit and storage hub for cocaine shipments through its Pacific ports, the territorial expansion of transnational organized crime, and a sequence of executive responses culminating in the declaration of an "internal armed conflict" (Decrees 111, 9 January 2024; 218, 7 April 2024; 55, 16 July 2025; and 424, 18 June 2026). Public debate has frequently attributed the wave to social causes -- particularly the deterioration of the labor market -- while the government has framed the crisis primarily as a war against organized crime.

This paper subjects the labor market channel to systematic empirical scrutiny at the provincial level, the finest geographic scale for which official data are publicly available. Ecuador's labor market displays a paradoxical profile: open unemployment is low (3.48\% in ENEMDU 2024-II), but underemployment is high (20.97\%) and adequate employment covers only 35.01\% of the labor force -- a combination typical of economies with large informal sectors, where the relevant margin for criminal opportunity cost is the quality and stability of licit income rather than the unemployment rate per se. The central question is twofold. First, how strongly are provincial labor market conditions associated with provincial homicide rates between 2018 and 2026, once geographic and temporal heterogeneity are taken into account? Second, is there evidence that the state's exceptional response (Decrees 111 and successors) altered the trajectory of homicides?

A second force shapes the period. El Ni\~no episodes redistribute rainfall across Ecuador, flooding the coastal lowlands and drying parts of the highlands, and they fall hardest on provinces whose employment depends on agriculture. If labor income is a driver of lethal violence, an external climate shock to that income should move homicides in agriculture-dependent provinces while leaving others comparatively unaffected. This yields a test that does not rely on comparing levels across provinces, which are confounded by the geography of drug trafficking, and whose timing is by construction unrelated to Ecuadorian homicide trends. Recent cross-country evidence, however, finds that El Ni\~no conditions reduce post-harvest violence in exposed agricultural regions (Ubilava, 2026), so the direction of the climate--income link is not settled. We implement it as a difference-in-differences design in which El Ni\~no episodes, dated with the Oceanic Ni\~no Index, interact with a predetermined measure of provincial exposure. The design also disciplines the reading of the most recent data: a strong El Ni\~no episode has been underway since May 2026, so the closing months of 2026 combine any change in criminal violence with the direct effect of the climate shock.

We address these questions with a balanced province--month panel of 24 provinces (2018M1--2026M8, 2,496 observations) and its quarterly analogue (2018Q1--2026Q2, 816 observations), constructed exclusively from official sources: incident-level homicide records from the DINASED registry of the Ministry of the Interior, population projections from INEC, provincial labor indicators computed from ENEMDU microdata (2024Q2, the most recent quarterly cross-section, with the May 2026 monthly cross-section as a robustness check), the Oceanic Ni\~no Index of the NOAA Climate Prediction Center, and CONALI/IGM provincial boundaries. The empirical strategy is inferential: a difference-in-differences design that treats El Ni\~no episodes as exogenous shocks to agricultural income, a dynamic event study around Decreto 111 with a placebo event in 2021Q1 and with controls for El Ni\~no exposure, a synthetic control method (SCM) for Esmeraldas, and descriptive cross-sectional comparisons (N = 24). Inference accounts for the small number of provinces with wild cluster bootstrap and randomization tests. We also document the data extensions required for credible causal inference.

The paper makes four contributions. First, it provides the first systematic, reproducible description of the homicide wave at the provincial level using official administrative data, including an external validation against the independent bulletin of the Observatorio Ecuatoriano de Crimen Organizado (OECO). Second, it delivers an inferential assessment of the labor market channel that does not rest on cross-sectional correlations: El Ni\~no episodes, dated with the Oceanic Ni\~no Index, serve as exogenous shocks to agricultural income, and difference-in-differences estimates are consistent with a small and statistically fragile association in agriculture-dependent provinces -- a pattern coherent with the international literature, which finds unemployment effects on property crime, with weaker and less consistent evidence for homicides (Chiricos, 1987; Raphael \& Winter-Ebmer, 2001; Edmark, 2005; Draca \& Machin, 2015). Third, it applies modern quasi-experimental tools -- event studies with placebo designs and synthetic controls -- to the timing of the security response, showing that the wave preceded the decrees and that no significant differential change followed them, also when El Ni\~no exposure is controlled for, while being explicit about the inferential limits of these tools with 24 clusters. A spatial analysis and subgroup estimates probe the scope for spillovers and the mechanism behind the climate association. Fourth, it translates the findings into concrete, evidence-labeled recommendations for senior policymakers.

Four caveats frame the analysis. First, the labor inputs cover a single quarterly ENEMDU cross-section (2024-II): provincial labor indicators are time-invariant in our data, which prevents the estimation of long-run elasticities and limits identification to cross-sectional variation. Second, this is not a causal exercise: fixed effects do not eliminate omitted variables such as police deployment, armed group presence, migration, or drug market shocks, and reverse causality (crime destroying employment) is a documented concern (IMF, 2024). Third, administrative homicide records are "subject to variations" according to the official metadata itself. Fourth, a strong El Ni\~no episode has been underway since May 2026: the closing months of 2026 are not yet in the data and, once available, cannot be interpreted without an explicit adjustment for climate conditions. The paper reports these limitations explicitly and repeatedly, because the policy stakes of misreading correlation as causation are high.

The remainder of the paper is organized as follows. Section 2 describes the data sources, the construction of the panel, and the descriptive evidence. Section 3 presents the econometric framework. Section 4 reports the results. Section 5 discusses the findings in light of the international literature and derives policy implications with explicit evidence labels. Section 6 concludes.

\section{Data and descriptive evidence}
\subsection{Data sources}

All data come from official sources. Homicide records correspond to the vintage of the Ministry's open-data files last modified on 18 September 2026 and retrieved on 27 September 2026; the population, geography, and 2024-II labor inputs were retrieved on 14 August 2026, and the May 2026 labor cross-section on 12 December 2026.

\textit{Homicides.} Incident-level records of intentional homicides (one row per victim) come from the DINASED registry of the Ministry of the Interior, published through the Ecuadorian open-data portal (datosabiertos.gob.ec). The dataset contains 39,821 records for 2014--2025 plus 5,676 for January--August 2026. Relative to the vintage used in the first version of this paper (files retrieved on 14 August 2026), the annual totals for 2018--2025 are unchanged except for 2023, which falls from 8,248 to 8,247; the 2026 partial count is not directly comparable across vintages, since the earlier vintage covered January--June 2026 (4,154 records) and the current vintage covers January--August 2026 (5,676 records). Duplicate records, identical in all 33 published fields (0.5\% of the 2018--2026 file), are retained, so that the totals match the published registry. Records were aggregated to the province--quarter level using the two-digit DPA (Divisi\'on Pol\'itico-Administrativa) provincial code as the join key.

\textit{Population.} Denominators are INEC population projections (2024 revision, 2022 Census base; 1990--2035 series), used to compute homicide rates per 100,000 inhabitants. These are projections, not census counts, and therefore introduce a source of measurement error that is likely modest for provincial rates over this horizon.

\textit{Labor market.} Provincial unemployment, underemployment, and adequate employment rates are computed from ENEMDU (Encuesta Nacional de Empleo, Desempleo y Subempleo) microdata for 2024-II, the most recent quarterly cross-section released by INEC, using expansion factors (\texttt{fexp}) and validated against the official INEC bulletin. Official tabulations do not provide provincial disaggregation, which is why microdata processing is required. INEC has since released monthly microdata through May 2026; the May 2026 cross-section is used in Section 4 as a robustness check and is not the basis of the main estimates, because a single month contains too few respondents for stable provincial unemployment rates.

\textit{Climate.} El Ni\~no episodes are dated with the Oceanic Ni\~no Index (ONI) of the NOAA Climate Prediction Center, the three-month running mean of sea-surface temperature anomalies in the Ni\~no-3.4 region (NOAA Physical Sciences Laboratory, 2026). An El Ni\~no month is a month whose ONI value is at least $+0.5\,^{\circ}$C. The panel contains 31 El Ni\~no months in four episodes: September 2018--June 2019, October 2019--March 2020, June 2023--April 2024, and the ongoing episode that began in May 2026 (May--August 2026 within the panel; the ONI file used here ends in October 2026 at $+2.73\,^{\circ}$C, the highest value of the period). Fourteen of the 31 months have ONI values of at least $+1.0\,^{\circ}$C. Provincial exposure is the share of employed persons working in agriculture, computed from the ENEMDU 2024-II microdata with expansion factors (unweighted provincial mean 42.5\%, range 6.7\%--82.0\%).

\textit{Geography.} Provincial boundaries (24 provinces) come from the CONALI/IGM territorial organization file for 2025 (EPSG:32717, reprojected to EPSG:4326).

\textit{External contrast.} The OECO (Observatorio Ecuatoriano de Crimen Organizado, PADF) semi-annual bulletin S1-2025 reports 4,619 intentional homicides for the first half of 2025, against 4,659 in the official dataset used here -- a difference of approximately 0.9\%, attributable to cut-off dates. This provides an independent validation of the primary source.

\subsection{Panel construction}

The analysis uses a balanced panel of 24 provinces $\times$ 34 quarters = 816 observations spanning 2018Q1--2026Q2. Homicide counts are aggregated by province and quarter of occurrence; rates per 100,000 are computed with the corresponding annual population projection. Labor indicators are provincial rates from the 2024-II cross-section -- time-invariant in the panel, which limits what cross-sectional comparisons can identify (Section 3.2). The primary inferential analysis (Section 3.4) uses the monthly analogue, a balanced panel of 24 provinces $\times$ 104 months (2,496 observations, January 2018--August 2026). The third quarter of 2026 is incomplete in the current vintage (July and August only) and is therefore excluded from the quarterly panel; it enters only the monthly and January--August comparisons below. Gal\'apagos reports no homicides in 2025 or in January--August 2026; it is retained in the panel with zero counts for those periods.

\subsection{The national series}

\begin{figure}[htbp]
  \centering
  \includegraphics[width=0.92\textwidth]{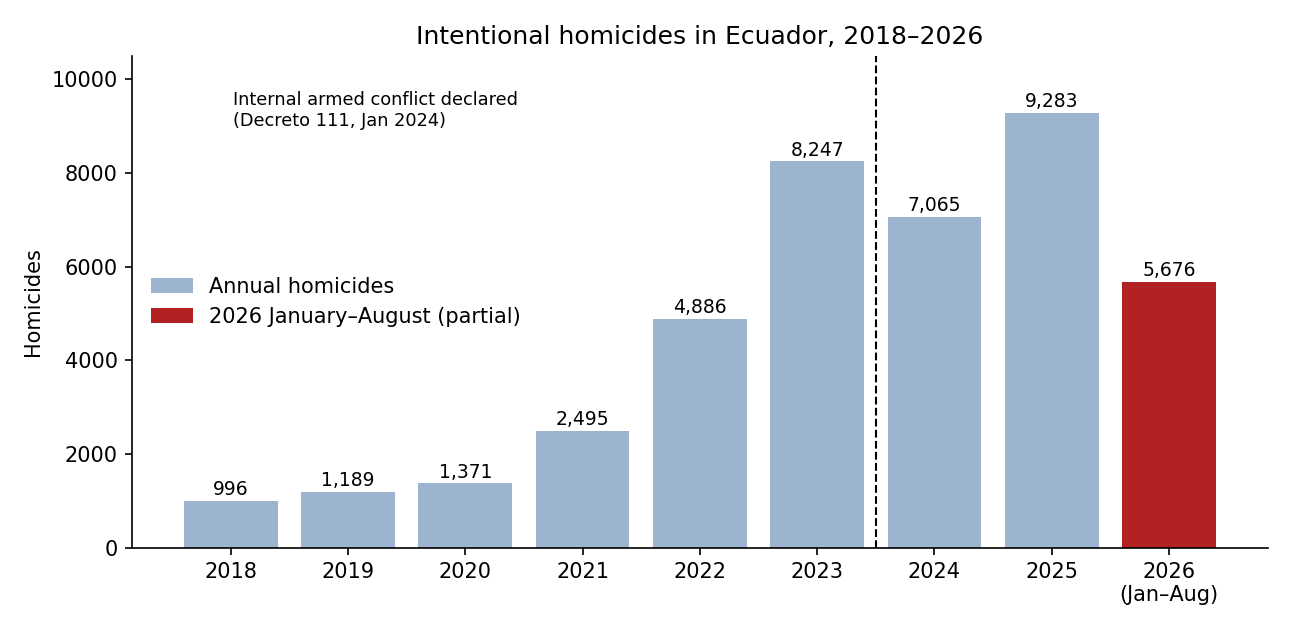}
  \caption{Intentional homicides in Ecuador, 2018--2026. Annual counts (2026 shown as the January--August partial count, in red). Source: DINASED (Ministry of the Interior); authors' calculations.}
  \label{fig:serie}
\end{figure}

\begin{figure}[htbp]
  \centering
  \includegraphics[width=0.98\textwidth]{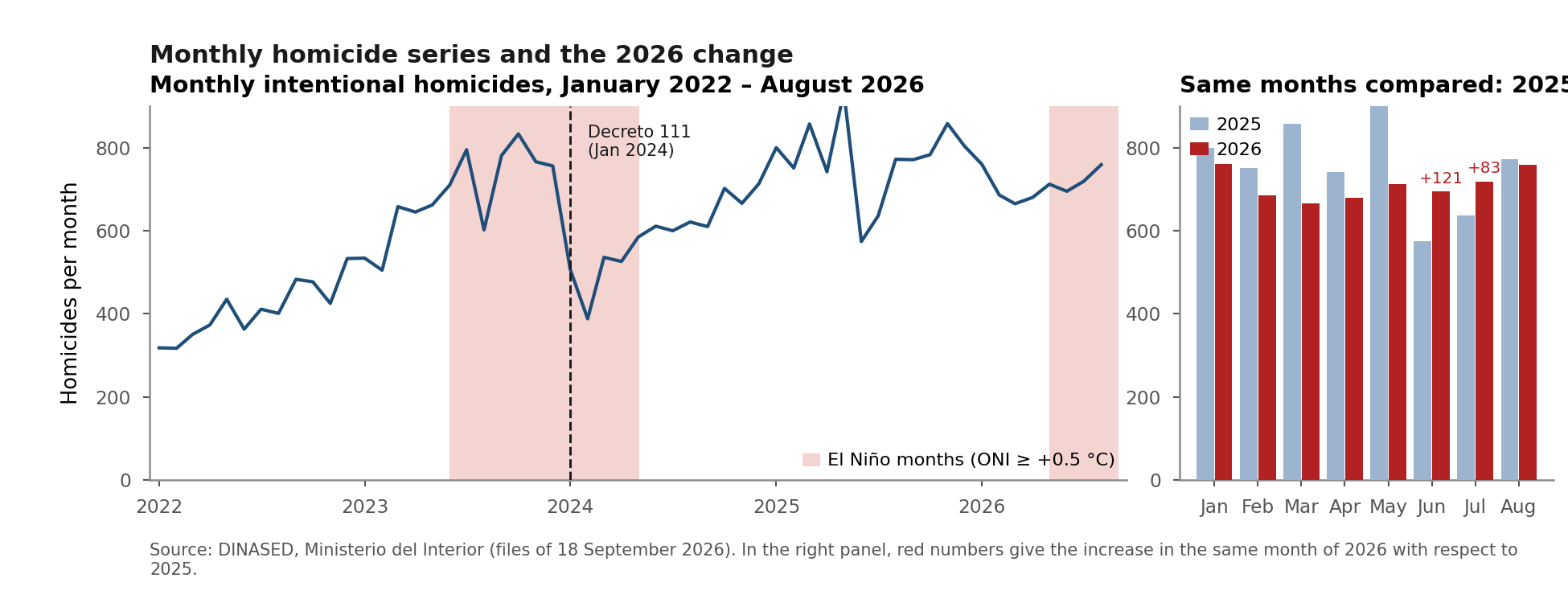}
  \caption{Monthly intentional homicides. Left: January 2022--August 2026. Right: same months of 2025 and 2026. Source: DINASED (Ministry of the Interior); authors' calculations.}
  \label{fig:mensual}
\end{figure}

Figure~\ref{fig:serie} presents the national series of intentional homicides (annual counts, 2018--2025, and the January--August 2026 partial count). The series documents four phases: relative stability around 996 victims in 2018; a first acceleration beginning in 2021 (2,495 victims); an explosive rise through 2023 (8,247 victims); and persistently high levels in 2024--2025, culminating in 9,283 victims in 2025. The national rate reached 51.3 per 100,000 in 2025, among the highest in Latin America. Between January and August 2026, 5,676 homicides were recorded: 6.4\% fewer than in the same eight months of 2025 (6,067), but 29.8\% more than in January--August 2024 (4,374). The corresponding eight-month rate fell from 33.5 to 31.1 per 100,000. Figure~\ref{fig:mensual} shows that monthly counts in 2026 have stayed within a narrow band of 665 to 760 homicides, after the peak of 935 recorded in May 2025: lethality has stopped rising, but it remains close to the record level of 2025.

\subsection{Provincial concentration and geographic breadth}

\begin{figure}[htbp]
  \centering
  \includegraphics[width=\textwidth]{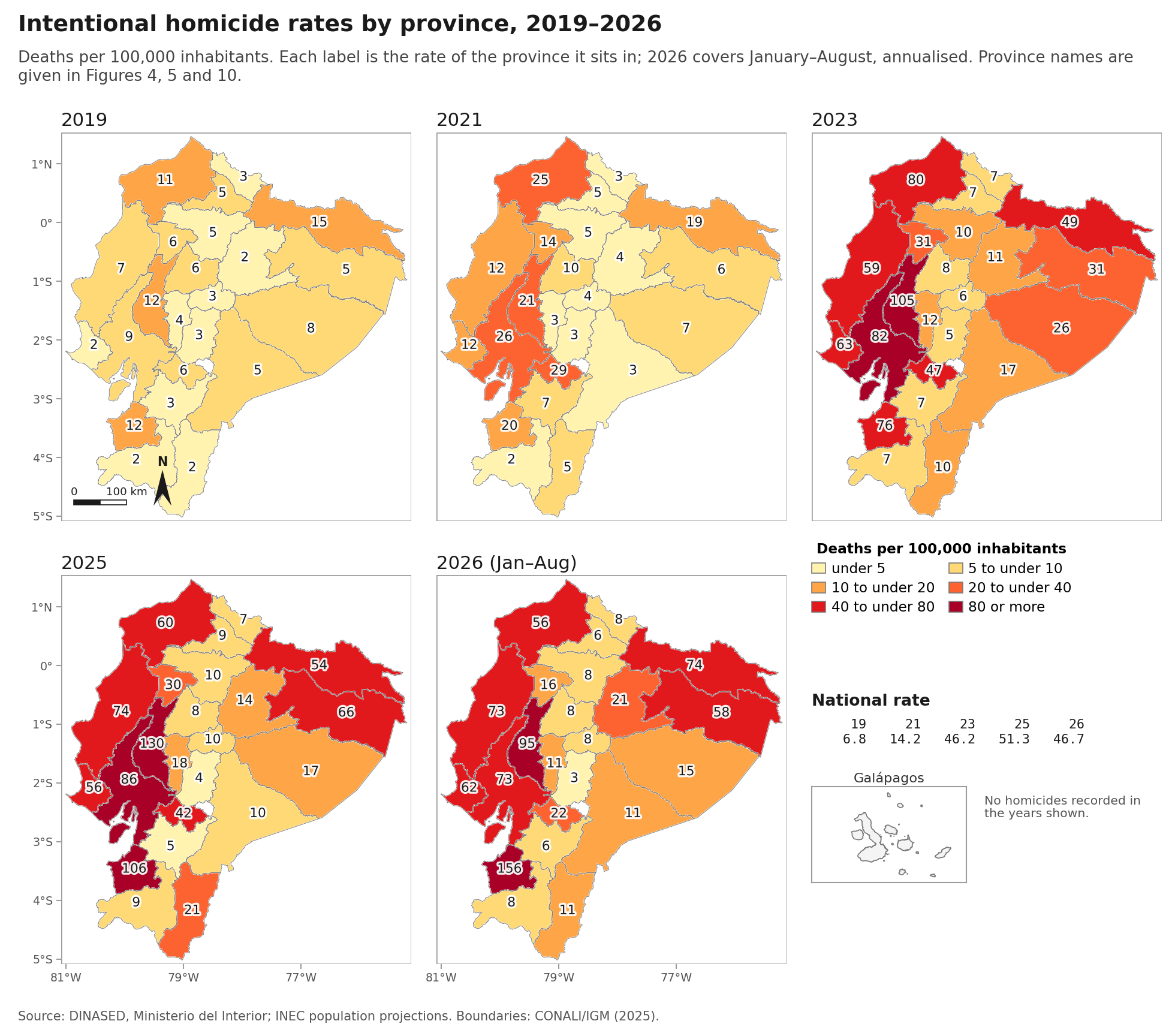}
  \caption{Provincial homicide rates per 100,000 inhabitants, selected years. The 2026 panel covers January--August, annualised. Source: DINASED records and INEC population projections; CONALI/IGM boundaries.}
  \label{fig:mapa}
\end{figure}

\begin{figure}[htbp]
  \centering
  \includegraphics[width=0.80\textwidth]{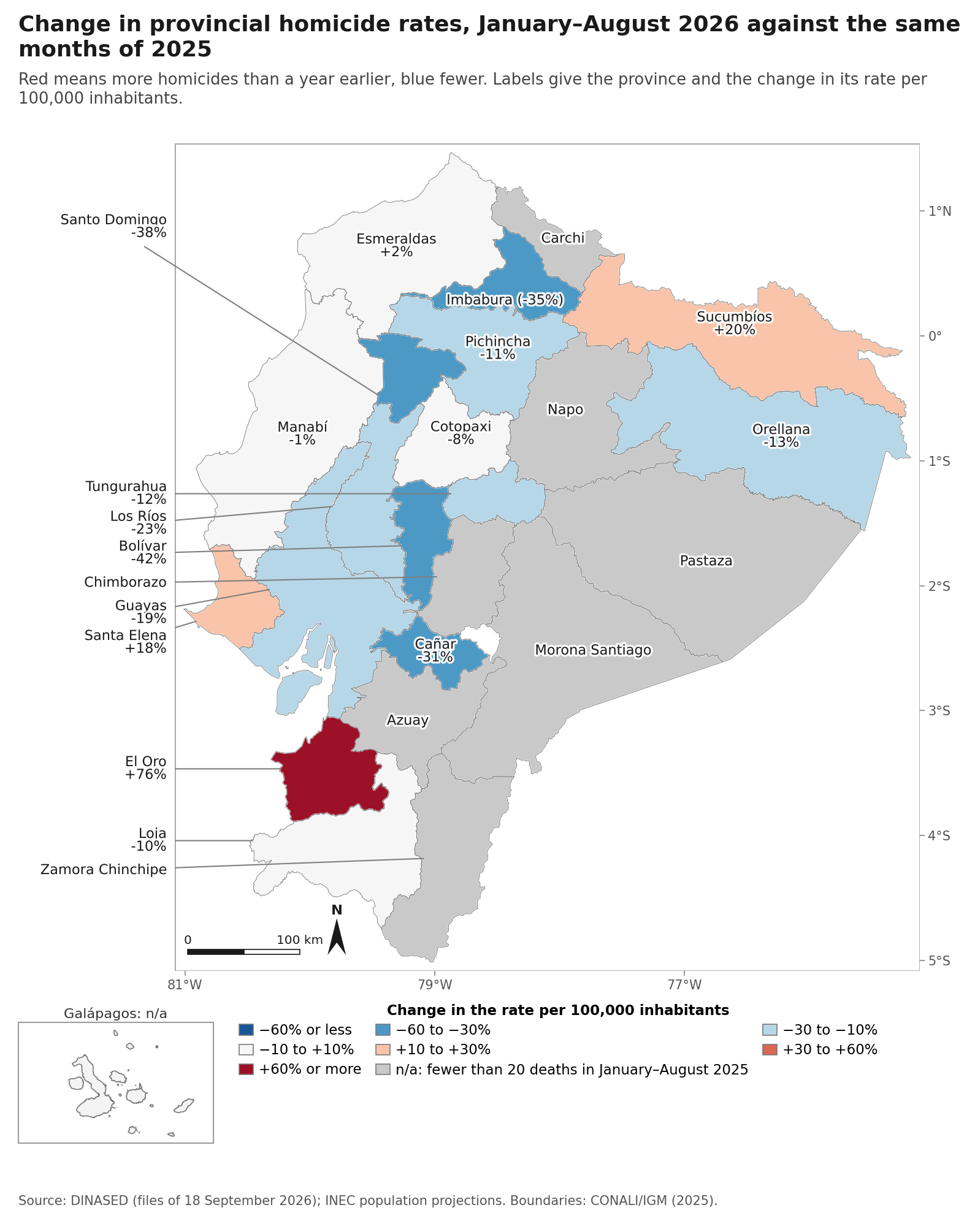}
  \caption{Change in provincial homicide rates, January--August 2026 versus the same months of 2025. Provinces with fewer than 20 deaths in January--August 2025 are shown in grey. Source: DINASED; INEC.}
  \label{fig:cambio}
\end{figure}

The wave is heavily concentrated but not confined to one province. Guayas, home to the port of Guayaquil, accounts for 44.2\% of accumulated homicides over 2018--2025, yet re-estimating the series excluding Guayas shows the same upward direction: homicides outside Guayas rose 34.7\% in 2025 relative to 2024 (in Guayas itself the increase was 27.5\%), and provincial maps (Figure~\ref{fig:mapa}) show deterioration extending along the coast (Los R\'ios, Manab\'i, El Oro, Esmeraldas) and beyond. The crisis is a national phenomenon with a strong epicenter, not a Guayas-specific anomaly. The partial data for 2026 add a nuance: of the 391 fewer homicides recorded between January and August 2026 relative to the same months of 2025, Guayas accounts for 511 (its count falling from 2,851 to 2,340, $-$17.9\%), while the remaining 23 provinces together recorded 3,336 homicides, 3.7\% more than a year earlier. Ten of the 24 provinces record more homicides than in January--August 2025; among the most affected provinces, El Oro stands out with 788 homicides, 77.1\% more than a year earlier (Figure~\ref{fig:cambio}).

\subsection{What changed in the composition of victims}

Table~\ref{tab:composicion} describes what changed as the wave grew. Deaths involving a firearm rose from 54\% of records in 2018--2020 to 87\% in 2024--August 2026, and victims aged 15 to 29 from 37\% to 48\%. The share of incidents recorded in rural areas first fell, from 31\% to 19\%, and then rose again to 23\%. The share of women among victims fell from 13\% to 8\%. These shifts are consistent with a wave driven by armed groups and the recruitment of young men rather than with a deterioration of everyday disputes spread evenly across the population.

\begin{table}[htbp]
  \centering
  \small
  \caption{Composition of intentional homicide victims by period (percentage of records).}
  \label{tab:composicion}
  \begin{tabular}{lccc}
    \toprule
    & 2018--2020 & 2021--2023 & 2024--Aug.\ 2026 \\
    \midrule
    Records & 3,556 & 15,628 & 22,024 \\
    \midrule
    \multicolumn{4}{l}{\textit{Type of death (\%)}} \\
    \quad Asesinato & 74.0 & 90.5 & 94.1 \\
    \quad Homicidio & 19.6 & 7.2 & 4.6 \\
    \quad Femicidio & 5.6 & 1.7 & 0.9 \\
    \quad Sicariato & 0.8 & 0.6 & 0.4 \\
    \midrule
    Firearm involved (\%) & 54.1 & 83.3 & 86.7 \\
    Rural location (\%) & 30.6 & 18.9 & 23.2 \\
    Female victim (\%) & 12.8 & 8.0 & 8.2 \\
    Victim aged 15--29 (\%) & 36.6 & 45.6 & 48.0 \\
    \bottomrule
  \end{tabular}
  \par\vspace{3pt}\noindent\small\textit{Note.}Percentages are computed over records with information for each field. Source: DINASED; authors' calculations.
  
\end{table}

\subsection{The labor market profile}

The ENEMDU 2024-II national profile is one of low open unemployment but widespread precariousness: unemployment 3.48\%, underemployment 20.97\%, and adequate employment 35.01\%. The most recent release, the May 2026 monthly ENEMDU, describes a similar profile (unemployment 3.06\%, underemployment 18.32\%, adequate employment 36.60\%). This is the canonical profile of a highly informal labor market, in which the opportunity cost of illegal activity is determined less by the unemployment rate than by the availability and quality of licit income (Fajnzylber et al., 2002a; Britto et al., 2022). Provincial variation in these indicators, together with 2025 provincial homicide rates, is the raw material for the correlations of Section 4.

Table~\ref{tab:descriptivos} reports the provincial distribution of the three labor indicators and of the 2025 homicide rate (N = 24 provinces). Provincial unemployment averages 3.05\% (SD 2.19, range 0.37--8.91), underemployment 19.77\% (SD 5.85, range 6.81--30.72), and adequate employment 29.58\% (SD 11.33, range 8.78--52.67); the 2025 provincial homicide rate averages 35.29 per 100,000 (SD 36.05, range 0--130.41). Only the national labor figures are verified against the official bulletin: unemployment 3.48\%, underemployment 20.97\%, and adequate employment 35.01\% (INEC, ENEMDU 2024-II).

\begin{table}[htbp]
  \centering
  \small
  \caption{Provincial distribution of labor indicators (ENEMDU 2024-II) and homicide rates (2025): descriptive statistics, N = 24 provinces.}
  \label{tab:descriptivos}
  \begin{tabular}{lcccc}
    \toprule
    Variable & Mean & SD & Min & Max \\
    \midrule
    Unemployment (\% of labor force, 2024-II) & 3.05 & 2.19 & 0.37 & 8.91 \\
    Underemployment (\%, 2024-II) & 19.77 & 5.85 & 6.81 & 30.72 \\
    Adequate employment (\%, 2024-II) & 29.58 & 11.33 & 8.78 & 52.67 \\
    Homicide rate 2025 (per 100,000) & 35.29 & 36.05 & 0.00 & 130.41 \\
    \bottomrule
  \end{tabular}
  \par\vspace{3pt}\noindent\small\textit{Note. }Source: ENEMDU 2024-II microdata (INEC) and DINASED homicide records, authors' calculations. Homicide rates computed with INEC population projections. Gal\'apagos records zero homicides and is included with rate 0.
  
\end{table}

\subsection{Limitations of the data}

Five limitations are acknowledged. First, labor indicators with adequate provincial sample sizes are available for a single quarter, so the panel cannot support temporal labor variation or long-run elasticity estimates. Second, homicide records are administrative and "subject to variations" per official metadata -- across the two vintages used in this paper, the annual totals for 2018--2025 differ only for 2023 (8,248 to 8,247) -- and they exclude other crimes and unclassified violent deaths. Third, population denominators are projections. Fourth, the open-data portal's web-application firewall blocks programmatic downloads (HTTP 403) and, at the time of this revision, also blocked browser access from the authors' network, so the cut covering September--December 2026 could not be incorporated; the current vintage (files last modified 18 September 2026) ends with the 5,676 records for January--August 2026. This constrains replication and argues for archiving each data vintage alongside the replication code. Fifth, a strong El Ni\~no episode has been underway since May 2026: the ONI rose from $-0.4\,^{\circ}$C in January 2026 to $+2.73\,^{\circ}$C by October 2026, the highest value of the period (NOAA Climate Prediction Center, 2026), and Ecuador has been under a national red alert since 29 August 2026 (Ministerio de Agricultura y Ganader\'ia del Ecuador, 2026). The months in which the episode affects Ecuador most directly, from September 2026 onwards, are not yet in the data. Once they are released, they must be analysed with an explicit climate term: a year-on-year comparison that ignores the episode would attribute its effects -- on violence through income and outdoor activity, and possibly on the recording of crimes -- to policy or to the trend of organized crime.

\section{Econometric framework}
The theoretical point of departure is the economic model of crime (Becker, 1968; Ehrlich, 1973), in which participation in illegal activity results from a rational comparison of the expected returns of legal and illegal opportunities, weighted by the probability and severity of sanctions. In this framework, a deterioration of the labor market lowers the opportunity cost of crime and should raise criminal activity (motivation effect), while falling income also reduces consumption opportunities for property crime (income effect); the net prediction is ambiguous and must be resolved empirically (Draca \& Machin, 2015). The empirical literature reviewed in Section 5 shows that the labor channel operates mainly on property crime, while homicide waves in Latin America respond to illicit markets, armed-group fragmentation, and state capacity. Against that backdrop, we estimate a deliberately modest set of specifications, each matched to what the available data can actually identify.

\subsection{A framework: labor income, climate shocks, and testable implications}

Three components determine the homicide rate of province $i$ in month $t$: permanent provincial fundamentals $a_i$ (the presence of organized crime, state capacity, the geography of trafficking routes), shocks common to the whole country $b_t$ (cocaine transit, national security policy), and the opportunity cost of legal activity, which we summarize by an index of labor income $\omega_{it}$:
$$ h_{it} = \exp(a_i + b_t) \left( \frac{\omega_{it}}{\bar{\omega}_i} \right)^{-\gamma}, \qquad \gamma \geq 0, $$
where $\bar{\omega}_i$ is the province's normal labor income and $\gamma$ is the elasticity of the homicide rate with respect to labor income: a one percent fall in income raises homicides by $\gamma$ percent, and $\gamma = 0$ if the labor market plays no role. El Ni\~no lowers labor income in proportion to the province's dependence on agriculture:
$$ \frac{\omega_{it}}{\bar{\omega}_i} = 1 - \kappa\, s_i E_t, \qquad 0 \leq \kappa\, s_i E_t < 1, $$
with $E_t$ the episode indicator and $s_i$ the agricultural employment share. Taking logarithms and using $\log(1 - x) \approx -x$ for small $x$ gives the estimating equation of Section 3.4:
$$ \log h_{it} = a_i + b_t - \gamma \log\!\big(1 - \kappa s_i E_t\big) \;\approx\; a_i + b_t + \gamma\kappa\, s_i E_t. $$
The coefficient of the interaction is therefore $\delta = \gamma\kappa$, the product of the income elasticity of homicide and the sensitivity of provincial income to the episode. Without a first stage that measures $\kappa$, $\hat{\delta}$ cannot separate the two parameters, which is why we read it as a reduced-form effect. The framework also shows why a recurrent climate oscillation cannot generate the wave: the term $\gamma\kappa s_i E_t$ is bounded, operates in 31 of 104 months and is absent in the others, whereas the national rate rose nine-fold between 2018 and 2025, which in this notation requires a movement in $a_i$ or $b_t$.

Four hypotheses follow. (H1) If labor income protects against lethal violence ($\gamma > 0$), El Ni\~no months raise homicides in exposed provinces, so $\delta > 0$. (H2) The effect scales with agricultural dependence, which is the content of the interaction with $s_i$. (H3) If the effect travels through rural labor income, its point estimate should be larger for incidents recorded in rural areas and for the young men who account for most victims. (H4) The effect is far too small to explain the wave; an estimate implying otherwise would indicate that the design is capturing the wave rather than the climate shock.

\subsection{Cross-sectional correlations (N = 24): descriptive background}

Because provincial labor indicators exist for a single ENEMDU quarter (2024-II), the first block of evidence is descriptive: Pearson and Spearman correlations between the three provincial labor rates and provincial homicide rates, computed in the 2025 annual cross-section and repeated with the May 2026 cross-section against the January--August 2026 rates. With 24 provinces, these correlations are coarse descriptive statistics, not causal evidence; their role is to benchmark the raw association behind the labor market narrative (Chiricos, 1987, warns that cross-sectional correlations tend to overstate causal effects).

\subsection{Panel regressions: two-way fixed effects and the identification limit of a single labor cross-section}

The second specification is the canonical two-way fixed-effects (TWFE) model for province \textit{i} in quarter \textit{t}:

$$ h_{it} = \alpha_i + \lambda_t + \beta \, \ell_i + \varepsilon_{it}, $$

where $h_{it}$ is the homicide rate per 100,000, $\alpha_i$ and $\lambda_t$ are province and period fixed effects, and $\ell_i$ is the provincial labor indicator. The central identification problem is transparent: with a single labor cross-section, $\ell_i$ is time-invariant and collinear with the province fixed effects, so $\beta$ is not identified in the within dimension. The identification limit is structural, not incidental: the available data cannot separate the level association between labor conditions and homicides from permanent provincial heterogeneity. The fallback specification is therefore a cross-sectional OLS regression of (log) provincial homicide rates on labor indicators with regional dummies (coast, highlands, Amazon, and Gal\'apagos grouping) and province-clustered standard errors, exploiting cross-province variation within regions. Given only 24 clusters, clustered inference uses the conservative t-distribution with G$-$1 degrees of freedom (Bertrand et al., 2004; MacKinnon \& Webb, 2017); no wild cluster bootstrap is reported for these cross-sectional estimates, which are descriptive, and the bootstrap is applied only to the panel design of Section 3.4. These estimates are reported as associations; they are not causal parameters. As a complementary check we also report a pooled OLS regression in levels on the full province--quarter panel with regional and quarter dummies; because the labor indicators are time-invariant, its coefficients are identified from cross-province differences in average rates, not from within-province variation.

\subsection{El Ni\~no episodes as exogenous labor-income shocks}

\begin{figure}[htbp]
  \centering
  \includegraphics[width=0.80\textwidth]{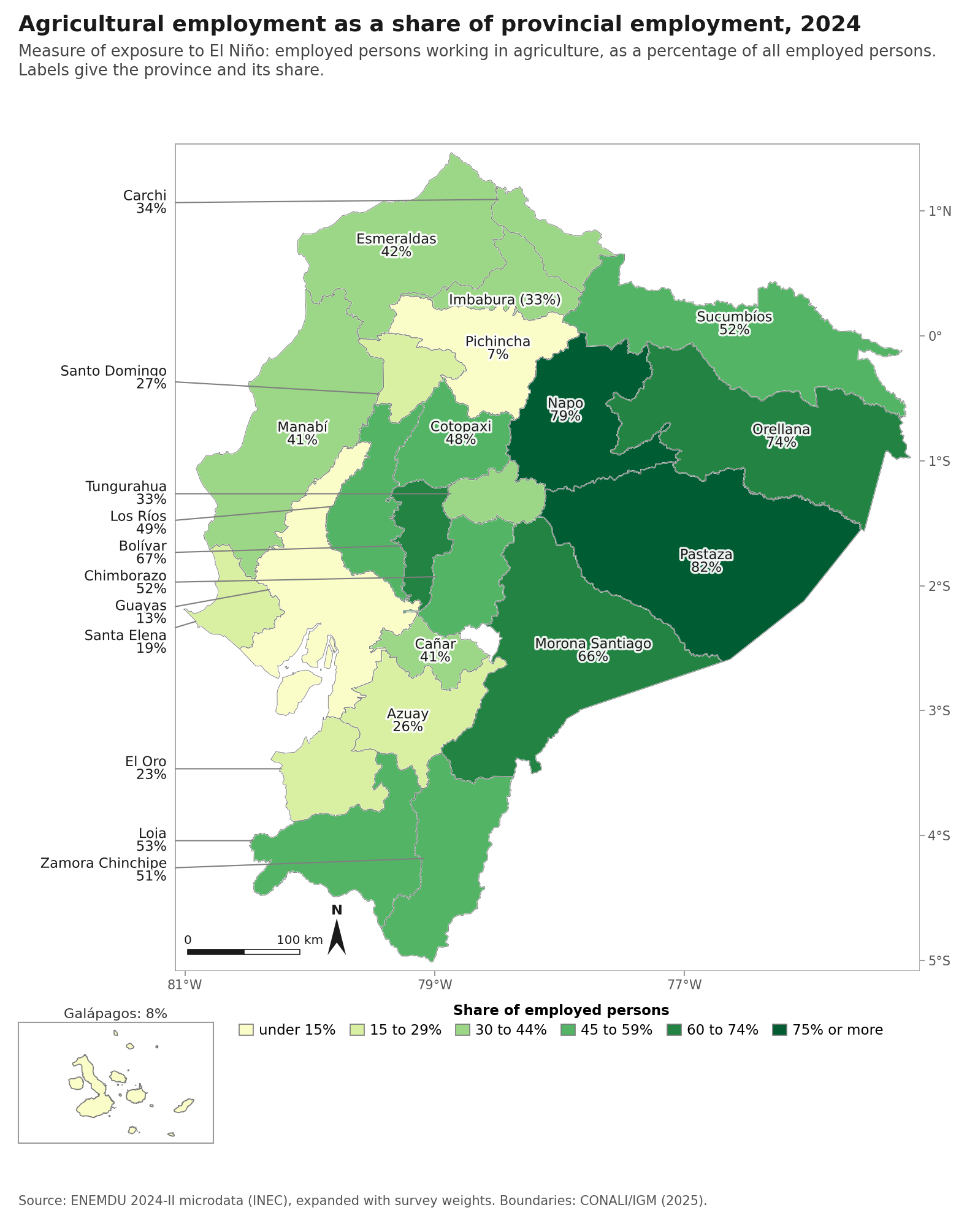}
  \caption{Provincial exposure to El Ni\~no: agricultural employment as a share of total employment, ENEMDU 2024-II. Source: INEC; boundaries from CONALI/IGM.}
  \label{fig:exposicion}
\end{figure}

The primary design exploits the timing of El Ni\~no episodes. El Ni\~no is determined by ocean--atmosphere dynamics in the tropical Pacific, and its timing is unrelated to homicide trends in Ecuadorian provinces. Its local expression -- heavy rain and flooding on the coast, drought in parts of the highlands -- falls disproportionately on provinces whose employment depends on agriculture. If deteriorating labor income raises lethal violence, an El Ni\~no episode should raise homicides more in agriculture-dependent provinces. We therefore estimate, on the province--month panel,

$$ \log(1+h_{it}) = \alpha_i + \lambda_t + \delta \, (E_t \times s_i) + \varepsilon_{it}, $$

where $h_{it}$ is the homicide rate per 100,000 in month $t$, $E_t$ indicates an El Ni\~no month, $s_i$ is the standardized agricultural employment share of province $i$, and $\alpha_i$ and $\lambda_t$ are province and month fixed effects. Month fixed effects absorb all national shocks, including the common evolution of the wave. The coefficient $\delta$ is the differential proportional change in the homicide rate of a province with an agricultural share one standard deviation above the mean. Because the outcome is $\log(1+h_{it})$, this proportional reading is exact only for small rates: verbal statements such as ``about 4\%'' are approximations in $\log(1+h)$ units. Figure~\ref{fig:exposicion} maps the exposure measure.

The design can be stated in potential outcomes. For each province and month, let $Y_{it}(1)$ and $Y_{it}(0)$ be the outcome if month $t$ is an El Ni\~no month and if it is not; the observed outcome is $Y_{it} = E_t Y_{it}(1) + (1 - E_t) Y_{it}(0)$. Because El Ni\~no also affects all provinces in common, the object of interest is the differential effect across exposure,
$$ \Delta_t = \frac{\mathrm{Cov}_i\big( Y_{it}(1) - Y_{it}(0),\, s_i \big)}{\mathrm{Var}_i(s_i)}, $$
the slope of the treatment effect on exposure in month $t$. Under the four assumptions below, $\hat{\delta}$ estimates a weighted average of the $\Delta_t$, and Proposition 1 in Appendix~\ref{ap:cerrada} shows exactly which average it is.

\textit{Assumption 1 (Exogenous timing, no confounding national shocks, no anticipation or carryover).} $\big\{ Y_{it}(0), Y_{it}(1) \big\}_{i,t}$ is independent of $\{ E_t \}_t$: El Ni\~no follows from ocean--atmosphere dynamics and its calendar is not influenced by Ecuadorian violence. The assumption excludes national shocks that coincide with the episodes and interact with provincial exposure: month fixed effects absorb national shocks to the extent that their effect is common to all provinces, but a shock concentrated in the episode months that hits exposed provinces differentially would be attributed to the episode. It also rules out anticipation of the onsets and carryover of the episodes into non-episode months: the episode indicator is dated to the episode months themselves, so outcomes in the other months must not reflect the episode.

\textit{Assumption 2 (Differential parallel trends).} In the absence of El Ni\~no, the change in the outcome between an episode month $t$ and any other month $t'$ is unrelated to exposure:
$$ \mathbb{E}\big[ \big( Y_{it}(0) - Y_{it'}(0) \big)\, s_i \big] = \mathbb{E}\big[ Y_{it}(0) - Y_{it'}(0) \big]\,\mathbb{E}[s_i] \qquad \text{for all } t, t'. $$
The assumption fails if provinces with more agricultural employment were on a different homicide trajectory for reasons unrelated to climate. It is probed with the event study, province-specific linear trends and province-by-calendar-month fixed effects.

\textit{Assumption 3 (No interference across provinces).} $Y_{it}(\cdot)$ depends on the episode only through $E_t$, not on the exposure of other provinces. Displacement after floods, mobile offenders and shared trafficking routes could violate it; Section 4.7 shows that spatial dependence in provincial rates is limited, which makes large spillovers less likely without ruling them out.

\textit{Assumption 4 (Predetermined exposure).} The exposure measure $s_i$ is not itself an outcome of the episodes. It is computed from the ENEMDU 2024-II cross-section, which postdates the 2018--2020 episodes; the assumption is that agricultural employment shares are slow-moving structural characteristics of a province, so measuring them after those episodes does not contaminate the design. The threat is that the earlier episodes durably reallocated employment across sectors -- for instance, if floods pushed workers out of agriculture precisely in provinces on different homicide trajectories -- in which case $s_i$ would partly reflect past episodes rather than predetermined vulnerability; with a single cross-section this cannot be tested directly, and we flag it as a limitation of the design.

The monthly event study probes Assumptions 1 and 2. It interacts exposure $s_i$ with indicators for relative months $k$ from the onsets of the two principal episodes (September 2018 and June 2023). The full specification uses the window $k \in \{-12, \ldots, 12\}$ and pools the months outside it into far bins, so that $k = -1$, the month immediately preceding an onset, is the only omitted category. Because 24 clusters limit how many coefficients can be tested jointly with adequate power, we also estimate a balanced-window specification that keeps only the months $k \in \{-8, \ldots, 12\}$ common to the two onsets (42 months) and excludes the rest; it contrasts fewer coefficients simultaneously and is the primary pre-trends check. Pre-trends are assessed with the joint $F$-test that all pre-period coefficients ($k \leq -2$) are zero: the test rejects in the full window ($F(11, 23) = 5.17$, $p < 0.001$; mean pre-period coefficient $-0.0801$, $p = 0.146$) but not in the balanced window ($F(7, 23) = 1.34$, $p = 0.279$; mean pre-period coefficient $-0.0502$, $p = 0.386$). Post-period coefficients are jointly significant in both windows ($F(13, 23) = 3.32$, $p = 0.006$ in the full window; $F = 3.239$, $p = 0.0067$ in the balanced window), with mean post-period coefficient $-0.0185$ ($p = 0.587$ and $p = 0.591$ respectively), though no individual post coefficient is significant.

The design is one of differential exposure. El Ni\~no also affects provinces through channels other than agricultural income, including outdoor activity, displacement and the operation of police and registry offices, so $\delta$ is a reduced-form effect of the episode on exposed provinces rather than the coefficient of a structural labor-market model.

Inference with $G = 24$ clusters is fragile (Bertrand et al., 2004; MacKinnon \& Webb, 2017), so we report three complementary procedures, described in Appendix~\ref{ap:inferencia}. Let $\tilde{x}_{it}$ and $\hat{\varepsilon}_{it}$ be the demeaned regressor and the residual, $g(it)$ the province of observation $(i,t)$, $N = GT$ and $K$ the number of parameters including the absorbed fixed effects. The province-clustered variance estimator is
$$ \widehat{V}(\hat{\delta}) = \frac{\displaystyle\sum_{g=1}^{G} \Big( \sum_{(i,t):\, g(it) = g} \tilde{x}_{it}\, \hat{\varepsilon}_{it} \Big)^{2}}{\Big( \displaystyle\sum_{i,t} \tilde{x}_{it}^{2} \Big)^{2}} \cdot \frac{G}{G-1} \cdot \frac{N-1}{N-K}, $$
with $p$-values from a $t(G-1)$ distribution. The wild cluster bootstrap imposes the null $\delta = 0$ and forms bootstrap errors $\hat{\varepsilon}_{it}^{*} = w_g\, \hat{\varepsilon}_{it}^{0}$, where $\hat{\varepsilon}^{0}$ are the residuals of the restricted model and $w_g$ takes the values $\pm\sqrt{3/2}$, $\pm 1$ and $\pm\sqrt{1/2}$ with equal probability (Webb weights; Webb, 2023); its $p$-value is the share of replications in which $|t^{*}| \geq |\hat{t}|$ (Cameron et al., 2008; Roodman et al., 2019). The bootstrap uses $B = 499$ replications for the base specification and the robustness variants, and $B = 299$ for the variant that adds seasonality and province-specific trends; with $B = 499$ the Monte Carlo standard error of a bootstrap $p$-value near 0.04 is approximately 0.009, so no conclusion rests on that $p$-value alone. Randomization inference is implemented in two ways. The first reassigns the vector of exposures $(s_1, \ldots, s_G)$ across provinces, keeps the treatment calendar fixed and reports
$$ p_{RI} = \frac{1}{M} \sum_{m=1}^{M} \mathbf{1}\Big[ \big| \hat{\delta}(\pi_m) \big| \geq \big| \hat{\delta} \big| \Big]. $$
With $M = 2{,}000$ permutations, the two-sided $p_{RI}$ for the base specification is 0.0655 and the one-sided $p_{RI}$ is 0.0325. The second implementation rotates the episode calendar: the exposure vector stays fixed and the El Ni\~no calendar is shifted circularly over the sample, which preserves the number, length and spacing of the episodes while changing their position; the two-sided $p$-value compares $|\hat{\delta}|$ with its value under the 103 non-trivial rotations, giving $p = 0.0962$ (9 of the 103 rotated calendars produce $|\hat{\delta}|$ at least as large; the $p$-value uses the conservative $(b+1)/(n+1)$ correction). The permutation asks whether the exposure assignment matters; the rotation asks whether the actual timing of the episodes, rather than an equally structured stretch of months, drives the estimate. With a standard error $\mathrm{se}(\hat{\delta})$, the smallest effect the design can detect at 80\% power and a two-sided 5\% level is $(t_{0.975,23} + t_{0.80,23})\,\mathrm{se}(\hat{\delta}) = 2.9262\,\mathrm{se}(\hat{\delta})$, using the $t(23)$ distribution of the clustered statistic rather than the normal approximation.

For counts by subgroup, which are sparse in small provinces, we estimate Poisson regressions with population as an offset (Correia et al., 2020):
$$ \mathbb{E}\big[ H_{it}^{(k)} \,\big|\, \cdot \big] = P_{it} \exp\big( \alpha_i^{(k)} + \lambda_t^{(k)} + \delta^{(k)} E_t s_i \big), $$
so that $\delta^{(k)}$ is the proportional effect of the episode on the homicide count of group $k$ per standard deviation of exposure. Differences between two groups $a$ and $b$ are tested by stacking their counts, allowing for group-specific province and month fixed effects, and adding the triple interaction
$$ \mathbb{E}\big[ H_{igt} \,\big|\, \cdot \big] = P_{it} \exp\big( \alpha_{ig} + \lambda_{tg} + \delta_a E_t s_i + (\delta_b - \delta_a)\, g\, E_t s_i \big), \qquad g \in \{0, 1\}, $$
whose last coefficient is the difference of interest.

As falsification tests we re-estimate the design on La Ni\~na months and on placebo windows of the same length as the true episodes that contain no El Ni\~no month. The placebo windows are pure falsifications, since they contain no climate episode; the La Ni\~na test is not a pure placebo, because La Ni\~na is itself a genuine climate shock operating through the same exposure channel with the opposite sign, so a non-zero coefficient there tests the specificity of the mechanism rather than the absence of contamination.

\subsection{Event study around Decreto 111 with a placebo in 2021Q1}

The third specification examines the timing of the state response. Decreto 111 (9 January 2024) declared an "internal armed conflict" and was followed by Decrees 218 (April 2024), 55 (July 2025), and 424 (June 2026). If the labor market channel contributed to the escalation, provinces with weaker labor markets should have followed a different trajectory around the decrees. We estimate a dynamic event study with province and quarter fixed effects, interacting relative-time indicators around 2024Q1 with membership in the labor-weaker tercile of provinces:

$$ \log(1+h_{it}) = \alpha_i + \lambda_t + \sum_{k \neq -1} \delta_k \, T_i \, D^k_{t} + \varepsilon_{it}, $$

where $h_{it}$ is the homicide rate per 100,000; $T_i$ indicates the eight provinces in the upper tercile of a labor-weakness index (the sum of the standardized unemployment and underemployment rates minus the standardized adequate employment rate in ENEMDU 2024-II: Esmeraldas, Imbabura, Loja, Manab\'i, Napo, Pastaza, Santa Elena, and Sucumb\'ios); $D^k_t$ indicates that quarter $t$ is $k$ quarters away from 2024Q1, with $k = -1$ as the base period and relative quarters binned at $-8$ and $+9$; and standard errors are clustered by province. Because the 2023--24 El Ni\~no episode overlaps the first year of the exceptional regime, the specification is also estimated with the interaction of El Ni\~no quarters and the agricultural share as an additional control. The coefficients $\hat{\delta}_k$ measure the differential change in the homicide trajectory of labor-weaker provinces relative to the other sixteen provinces. Pre-trends are assessed with a joint $F$-test of the pre-period coefficients ($k \leq -2$), read against 2023Q4 as the base quarter. Because the decree was applied nationally at a single date, the design contains no variation in treatment timing: it is a differential-exposure design rather than a comparison of treated and untreated units, so there are no "forbidden comparisons" between already-treated and not-yet-treated units, and the TWFE dynamic estimator is not subject to the heterogeneous-treatment-timing bias documented by de Chaisemartin \& D'Haultf{\oe}uille (2020) and Goodman-Bacon (2021); the interaction-weighted estimator of Sun \& Abraham (2021) coincides with the standard event study under a single treatment date (Callaway \& Sant'Anna, 2021; Borusyak et al., 2024). The event study is complemented by a placebo design assigning a pseudo-treatment to 2021Q1, before the escalation began. Two cautions govern its interpretation. First, the placebo is a falsification exercise of the estimation machinery, not a validation of parallel trends: pre-tests have low power, and conditioning the research design on their non-significance distorts inference (Roth, 2022). Second, SUTVA is an explicit risk given migration and commercial linkages among provinces, particularly between Guayas, Pichincha, and Esmeraldas.

\subsection{Synthetic control for Esmeraldas}

The fourth specification asks what would have happened to a high-lethality province in the absence of the post-2024 security regime. The synthetic control method (SCM) constructs the counterfactual of Esmeraldas as a convex combination of untreated donor provinces that replicates its pre-treatment trajectory in the outcome and in predictors (Abadie \& Gardeazabal, 2003; Abadie et al., 2010, 2015). Formally, with $Y_{1t}$ the outcome of the treated province in the pre-treatment period $t < T_0$ and $Y_{jt}$ that of the $J$ donors, the weights solve
$$ \mathbf{w}^{*} = \arg\min_{\mathbf{w} \in \mathcal{W}} \sum_{t < T_0} \Big( Y_{1t} - \sum_{j=2}^{J+1} w_j\, Y_{jt} \Big)^{2}, \qquad \mathcal{W} = \Big\{ \mathbf{w} : w_j \geq 0,\ \sum_{j=2}^{J+1} w_j = 1 \Big\}, $$
the post-treatment gap is $R_{1t} = Y_{1t} - \sum_j w_j^{*} Y_{jt}$ for $t \geq T_0$, and the two-sided placebo $p$-value is the share of units whose average gap is at least as large in absolute value:
$$ p = \frac{1}{J+1} \sum_{j=1}^{J+1} \mathbf{1}\Big[ \big| \bar{R}_j \big| \geq \big| \bar{R}_1 \big| \Big]. $$ The donor pool comprises the other 23 provinces; the pre-treatment window covers 2018Q1--2023Q4 and the post-treatment window 2024Q1--2026Q2. Inference relies on placebo permutation -- comparing the post-treatment gap of Esmeraldas with the distribution of gaps obtained by treating each donor province fictitiously -- which, with 24 units, yields a minimum achievable placebo p-value of approximately 1/24. The reported statistics (pre-treatment RMSE of 4.78 and mean post-treatment gap of $-$4.47 homicides per 100,000) are therefore illustrative of a single case, not fine-grained inference, and must not be read as an evaluation of any specific intervention in Esmeraldas (Abadie et al., 2010).

\subsection{Methods explicitly deferred: staggered DiD, Double ML, and related tools}

Several robust methods are part of the project's roadmap but are not applicable to the current data, and we document why rather than deploy them inappropriately. Staggered difference-in-differences estimators (de Chaisemartin \& D'Haultf{\oe}uille, 2020; Callaway \& Sant'Anna, 2021; Sun \& Abraham, 2021; Borusyak et al., 2024) add power only if the decrees of 2024--2026 were adopted at different dates across provinces; with a single national treatment date they collapse to the standard DiD and add nothing. Double/debiased machine learning (Chernozhukov et al., 2018) and causal forests (Wager \& Athey, 2018) require large samples and rich covariates and would need individual-level ENEMDU microdata; they are not estimable on an aggregate panel of 816 observations and 24 clusters. Regression discontinuity designs require a credible eligibility threshold, which does not exist in Ecuador's security legislation (Imbens \& Lemieux, 2008). Instrumental variables require an exogenous shifter of crime or employment; no credible instrument has been identified, and the crime$\rightarrow$employment direction remains unidentifiable with current data (Angrist \& Pischke, 2009). The binding constraint for all of these methods is data: a quarterly provincial ENEMDU panel since 2018, canton-level crime and labor data, and interoperable administrative records.

\section{Results}
\subsection{El Ni\~no episodes and homicides: difference-in-differences estimates}

\begin{figure}[htbp]
  \centering
  \includegraphics[width=\textwidth]{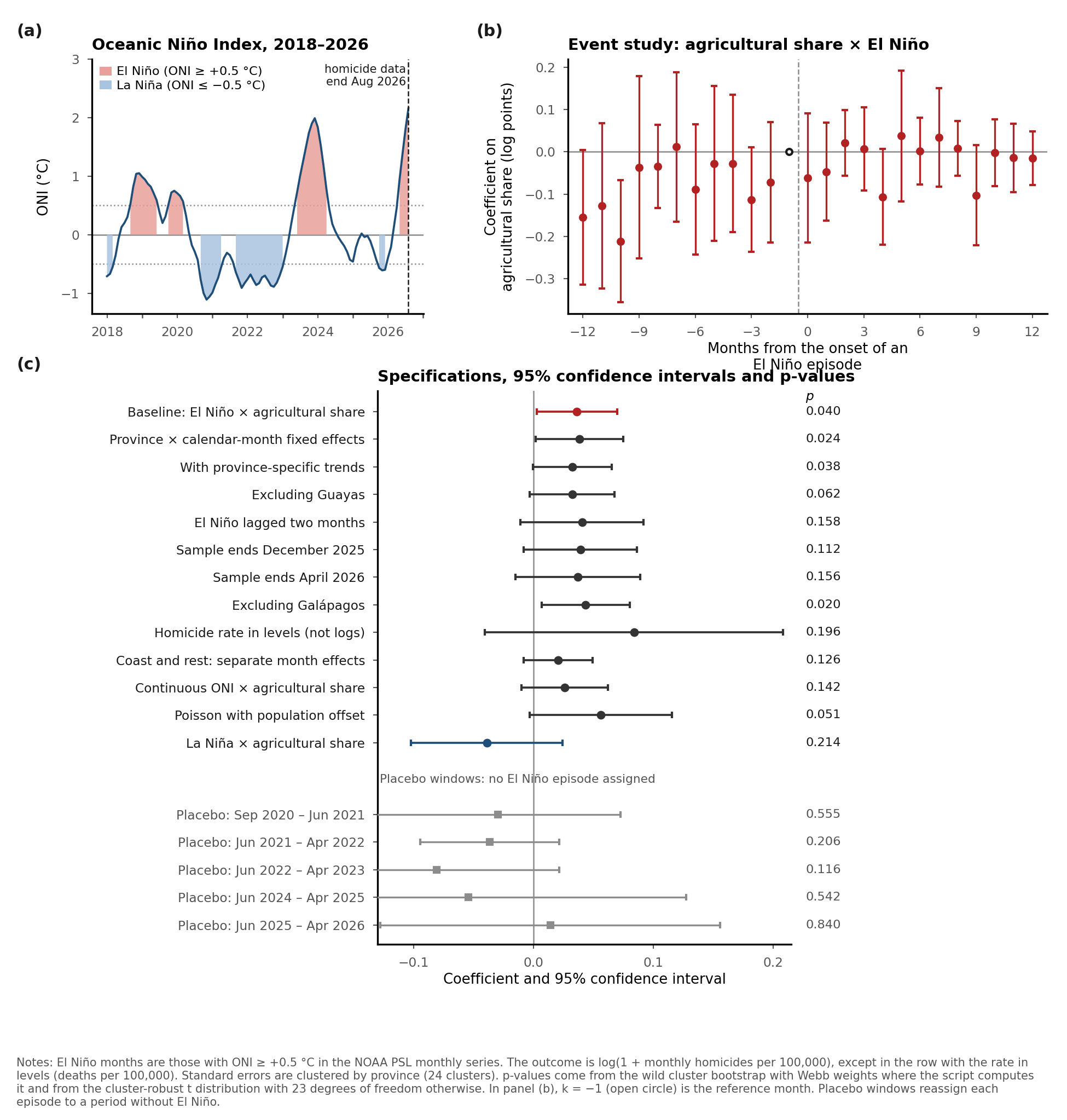}
  \caption{El Ni\~no episodes and provincial homicides. (a) Monthly Oceanic Ni\~no Index, 2018--2026, with El Ni\~no and La Ni\~na months shaded. (b) Event study of the agricultural employment share interacted with months from the onset of the two main El Ni\~no episodes (September 2018 and June 2023); the short episodes of 2019--20 and 2026 are excluded from this panel, and the open circle marks $k = -1$, the omitted reference month. (c) Coefficients with 95\% confidence intervals and p-values for the 13 specifications of Table~\ref{tab:elnino} that use the agricultural-share exposure and for the five placebo windows. Source: NOAA Climate Prediction Center, DINASED and INEC; authors' calculations.}
  \label{fig:elnino}
\end{figure}

Table~\ref{tab:elnino} and Figure~\ref{fig:elnino} report the primary estimates. In the baseline specification, a province whose agricultural employment share is one standard deviation above the mean is estimated to record a homicide rate 0.036 log points (about 4\%) higher in El Ni\~no months than in other months, relative to provinces with average exposure (SE 0.016; 95\% CI [0.003, 0.070]). Province-clustered inference gives p = 0.036, the wild cluster bootstrap gives p = 0.040, randomization inference over 2,000 reassignments of the exposure across provinces gives a two-sided p = 0.0655 (one-sided 0.0325), and rotating the episode blocks over the calendar while keeping the exposure fixed (103 rotations) gives p = 0.0962. The point estimate is stable under the adjustments that address the main threats to the design: 0.038 with province-by-calendar-month fixed effects, which absorb any province-specific seasonality; 0.032 with province-specific linear trends; 0.032 when Guayas is excluded; and 0.056 in a Poisson specification with a population offset. Placebo windows, each of the length of an episode and containing no El Ni\~no month, give insignificant estimates of either sign ($-$0.0296, p = 0.5549; $-$0.0364, p = 0.2058; $-$0.0806, p = 0.1157; $-$0.0543, p = 0.5425; +0.0140, p = 0.8403), and La Ni\~na months give a negative and insignificant coefficient ($-$0.039, p = 0.22). The event study in the middle panel of Figure~\ref{fig:elnino} -- months dated by distance to the onsets of September 2018 and June 2023, with $k = -1$ the only reference month -- gives a pre-onset average of $-$0.0801 (p = 0.146) on the full window, but the pre-onset coefficients are jointly significant there (F(11,23) = 5.17, p $<$ 0.001); on the balanced window $k = -8, \ldots, 12$ (42 months), the primary specification for pre-trends, the pre-onset average is $-$0.0502 (p = 0.386) and the joint test does not reject (F(7,23) = 1.34, p = 0.279). The post-onset coefficients average $-$0.0185 (p = 0.587 full window, p = 0.591 balanced) and none is individually significant, although the joint test rejects (F(13,23) = 3.32, p = 0.006 full window; F = 3.239, p = 0.0067 balanced). By onset, the 2018 episode gives a pre-onset average of 0.0417 (p = 0.206) and a post-onset average of 0.027 (p = 0.420); the 2023 episode gives $-$0.1461 (p = 0.138) and $-$0.064 (p = 0.261).

\begin{table}[htbp]
  \centering
  \small
  \caption{El Ni\~no episodes and provincial homicide rates: difference-in-differences estimates on the province--month panel (24 provinces $\times$ 104 months, N = 2,496). Outcome: log(1 + monthly homicide rate per 100,000).}
  \label{tab:elnino}
  \begin{tabular}{lcccc}
    \toprule
    & Coef. & SE & p-value & 95\% CI \\
    \midrule
    \multicolumn{5}{l}{\textit{El Ni\~no month $\times$ standardized agricultural employment share}} \\
    Baseline (province and month fixed effects) & +0.036 & 0.016 & 0.036 & [0.003, 0.070] \\
    \quad Province $\times$ calendar-month fixed effects & +0.038 & 0.018 & 0.039 & [0.002, 0.075] \\
    \quad Province-specific linear trends & +0.032 & 0.016 & 0.051 & [$-$0.000, 0.065] \\
    \quad Excluding Guayas & +0.032 & 0.017 & 0.072 & [$-$0.003, 0.068] \\
    \quad Episodes dated two months later & +0.041 & 0.025 & 0.117 & [$-$0.011, 0.092] \\
    \quad Sample ending December 2025 & +0.039 & 0.023 & 0.099 & [$-$0.008, 0.086] \\
    \quad Excluding the 2026 onset months & +0.037 & 0.025 & 0.156 & [$-$0.015, 0.089] \\
    \quad Excluding Gal\'apagos & +0.044 & 0.018 & 0.023 & [0.007, 0.080] \\
    \quad Outcome in levels (not logs) & +0.084 & 0.060 & 0.176 & [$-$0.041, 0.208] \\
    \quad Coast and rest with separate month effects & +0.021 & 0.014 & 0.154 & [$-$0.008, 0.049] \\
    \quad Continuous ONI $\times$ agricultural share & +0.026 & 0.017 & 0.150 & [$-$0.010, 0.062] \\
    \quad Poisson with population offset & +0.056 & 0.029 & 0.051 & -- \\
    \midrule
    \multicolumn{5}{l}{\textit{Falsification test}} \\
    La Ni\~na month $\times$ agricultural share & $-$0.039 & 0.031 & 0.217 & [$-$0.102, 0.024] \\
    \midrule
    \multicolumn{5}{l}{\textit{Alternative exposure: coastal provinces}} \\
    El Ni\~no month $\times$ coast & $-$0.109 & 0.042 & 0.016 & [$-$0.195, $-$0.022] \\
    \quad Province-specific linear trends & $-$0.015 & 0.050 & 0.770 & [$-$0.119, 0.089] \\
    \bottomrule
  \end{tabular}
  \par\vspace{3pt}\noindent\small\textit{Note.}p-values are based on province-clustered standard errors with $t(23)$ critical values. Wild cluster bootstrap p-values (499 replications, Webb weights) are 0.040 for the baseline, 0.024 with calendar-month fixed effects, 0.038 with province-specific trends and 0.020 excluding Gal\'apagos. Randomization inference over 2,000 reassignments of the exposure measure across provinces gives a two-sided p = 0.0655 (one-sided 0.0325) for the baseline, and rotating the episode blocks over the calendar while keeping the exposure fixed (103 rotations) gives p = 0.0962. Source: DINASED, INEC and NOAA Climate Prediction Center; authors' calculations.
  
\end{table}

The statistical basis of the result is thinner than these numbers suggest. Estimated episode by episode, the coefficient is positive in all four episodes but imprecise (0.0525, 0.0048, 0.0210 and 0.0206; none is individually significant). Excluding the onset months of 2026, when oceanic El Ni\~no conditions prevailed but local rainfall impacts had not yet begun, leaves the point estimate essentially unchanged (0.0370) and raises the standard error to 0.0252 (p = 0.156); restricting the sample to December 2025 gives 0.0391 (p = 0.0994). Dating the episodes two months later, to allow for the lag with which Ecuadorian rainfall responds, gives 0.0406 (p = 0.1165). We therefore read the evidence as a small positive association that is fragile across specifications. At 95\% confidence the baseline rules out a differential effect larger than 0.070 log points (about 7.2\%), and the specification without the 2026 months rules out one larger than 0.089 log points (about 9.3\%). Either bound is an order of magnitude too small to matter for a wave that multiplied the national rate by nine.

Two further results discipline the interpretation. First, the channel is not identified: El Ni\~no also affects provinces through outdoor activity, displacement and the operation of police and registry offices, so the coefficient is a reduced-form effect of the episode on exposed provinces rather than a structural parameter of the labor market. Second, a geographic exposure -- the seven coastal provinces -- yields estimates of either sign depending on the episode ($-$0.619 in 2018--19, $-$0.490 in 2019--20, +0.410 in 2023--24 and +0.512 in 2026) and a null estimate once province-specific trends are included ($-$0.015, p = 0.77). The coast is the epicenter of the wave, so any period interacted with a coastal indicator absorbs the wave's own trajectory. The agricultural share is less tied to that geography, which is why we use it, but it is not fully exempt from the same concern.

\subsection{Heterogeneity: where the effect appears}

Hypothesis H3 locates the effect in rural areas and among young men. Table~\ref{tab:heterogeneidad} re-estimates the design for groups of incidents, reporting the Poisson coefficient with a population offset next to the log-rate estimate. In the Poisson column the point estimates are larger for the groups the hypothesis singles out: 0.074 (p = 0.003) for incidents recorded in rural areas against 0.039 (p = 0.35) for urban incidents, 0.072 (p = 0.074) for male victims aged 15 to 29 against 0.040 (p = 0.225) for men aged 30 or more, and 0.060 (p = 0.188) for female victims; firearm incidents give 0.060 (p = 0.079). In the log-rate column the ordering is not systematic: the urban coefficient (0.026, p = 0.079) exceeds the rural one (0.017, p = 0.085), firearm incidents give the largest estimate (0.047, p = 0.017), and the estimates for men aged 30 or more (0.008, p = 0.449) and for female victims (0.013, p = 0.065) are the smallest. The differences between groups are not statistically significant: in the stacked Poisson model of Section 3.4 the rural--urban difference is $-$0.0351 (SE 0.0419, p = 0.402), the difference between younger and older male victims $-$0.0314 (SE 0.0415, p = 0.449), the difference by sex $-$0.0030 (SE 0.0953, p = 0.975), and the difference by weapon $-$0.0211 (SE 0.0466, p = 0.652). The larger coefficients for rural incidents and for young men are therefore suggestive of the labor-income channel the hypothesis proposes, but they are not conclusive, and we do not treat heterogeneity as a separate finding.

\begin{table}[htbp]
  \centering
  \small
  \caption{El Ni\~no episodes and homicides by group of incidents. Poisson coefficients (population offset, province and month fixed effects) and OLS coefficients on log(1 + monthly rate); province-clustered standard errors in parentheses.}
  \label{tab:heterogeneidad}
  \begin{tabular}{lcccc}
    \toprule
    & & \multicolumn{2}{c}{El Ni\~no month $\times$ agricultural share} \\
    \cmidrule(l){3-4}
    Group of incidents & Records & Poisson & OLS (log rate) \\
    \midrule
    All homicides & 41,208 & 0.056 (0.029) & 0.036 (0.016) \\
    Rural location & 9,134 & 0.074 (0.025) & 0.017 (0.009) \\
    Urban location & 32,073 & 0.039 (0.042) & 0.026 (0.014) \\
    Firearm involved & 34,030 & 0.060 (0.034) & 0.047 (0.018) \\
    No firearm involved & 7,178 & 0.039 (0.040) & 0.004 (0.012) \\
    Female victims & 3,510 & 0.060 (0.045) & 0.013 (0.007) \\
    Male victims aged 15--29 & 17,070 & 0.072 (0.040) & 0.032 (0.018) \\
    Male victims aged 30 or more & 19,241 & 0.040 (0.033) & 0.008 (0.010) \\
    Not classified as sicariato & 40,990 & 0.057 (0.030) & 0.036 (0.016) \\
    \bottomrule
  \end{tabular}
  \par\vspace{3pt}\noindent\small\textit{Note.}Groups overlap: location, weapon, sex and age classify the same set of records. Source: DINASED, INEC and NOAA Climate Prediction Center; authors' calculations.
  
\end{table}

\subsection{Robustness of the exposure measure and of the episode definition}

Two further checks concern the inputs of the design. The exposure measure is stable across survey rounds: the provincial agricultural share computed from the May 2026 ENEMDU (mean 41.2\%) correlates at 0.901 with the 2024-II measure (0.874 in ranks), and re-estimating the baseline with the 2026 measure gives 0.0439 (SE 0.016, p = 0.012). A stricter definition of episodes (ONI at or above 1.0\,$^{\circ}$C, 14 months) gives a similar point estimate, 0.0363, with a wide interval (SE 0.0522, p = 0.494), as expected when 17 of the 31 treated months are removed.

\subsection{Statistical power}

The confidence intervals convey more than significance tests. With the baseline standard error of 0.016, the smallest effect the design can detect with 80\% power at the 5\% level -- computed with the $t(23)$ critical values, like the tests -- is 0.0474 log points; on the sample through April 2026, without the 2026 onset months (SE 0.025), it is 0.0739. The design can therefore rule out moderate and large effects of El Ni\~no on exposed provinces, but it cannot reliably distinguish a small positive effect from zero, which is exactly the situation the estimates describe.

\subsection{Event study: the wave preceded the decrees}

\begin{figure}[htbp]
  \centering
  \includegraphics[width=0.95\textwidth]{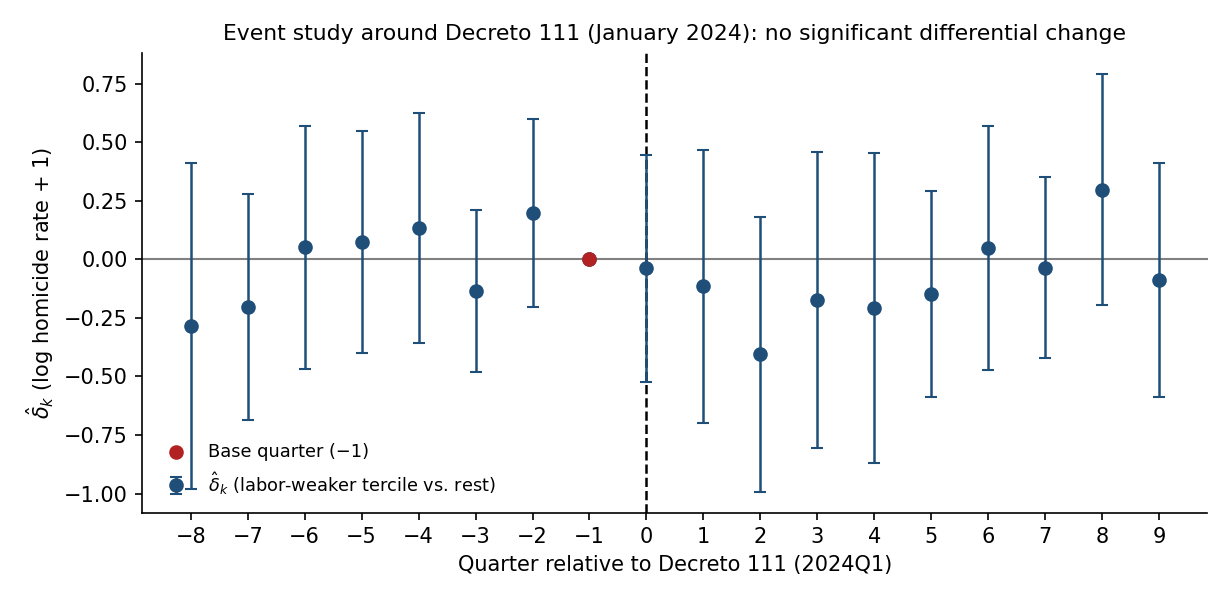}
  \caption{Event study around Decreto 111 (2024Q1): differential coefficients $\hat{\delta}_k$ for the labor-weaker tercile of provinces relative to the other provinces, with 95\% confidence intervals. No post-treatment coefficient is statistically significant.}
  \label{fig:event_study}
\end{figure}

The event study around 2024Q1 delivers a null result with a clear interpretation (Figure~\ref{fig:event_study}). The specification omits the single base quarter $k = -1$ and reports coefficients for bins from $k = -8$ to $k = +9$. None of the ten post-treatment coefficients ($k = 0, \ldots, 9$) is statistically significant at the 5\% level, individually or jointly (F(10,23) = 1.008, p = 0.466): the estimates do not detect a differential change in the homicide trajectory of labor-weaker provinces after Decreto 111 relative to the other provinces. Their mean is $-$0.086 log points, and the largest in absolute value ($-$0.41 at $k = 2$, p = 0.18) is not significant either. None of the seven pre-treatment coefficients for $k \leq -2$ is individually significant, and they are jointly insignificant as well (F(7,23) = 1.595, p = 0.187). This is not evidence that the decrees were effective or ineffective -- the exceptional regime produced no detectable break in the series, consistent with an escalation already fully under way before the first decree (the national count rose from 2,495 in 2021 to 8,247 in 2023).

Because the 2023--24 El Ni\~no episode overlaps the first year of the exceptional regime, we re-estimated the event study with two additional controls: the interaction of El Ni\~no quarters with the agricultural share (coefficient 0.0355, SE 0.0276, p = 0.199; the post-treatment mean moves from $-$0.086 to $-$0.071) and, for completeness, the interaction with the coastal indicator (coefficient $-$0.1892, SE 0.0536, p $<$ 0.001; the post-treatment mean moves to $-$0.105). In neither case does any post-treatment coefficient become significant. These controls are themselves hard to interpret -- the coastal interaction mainly absorbs the wave's own geography -- so the event study is consistent with, but cannot establish, the conclusion that the timing of the wave does not reflect the climate shock.

\begin{figure}[htbp]
  \centering
  \includegraphics[width=0.95\textwidth]{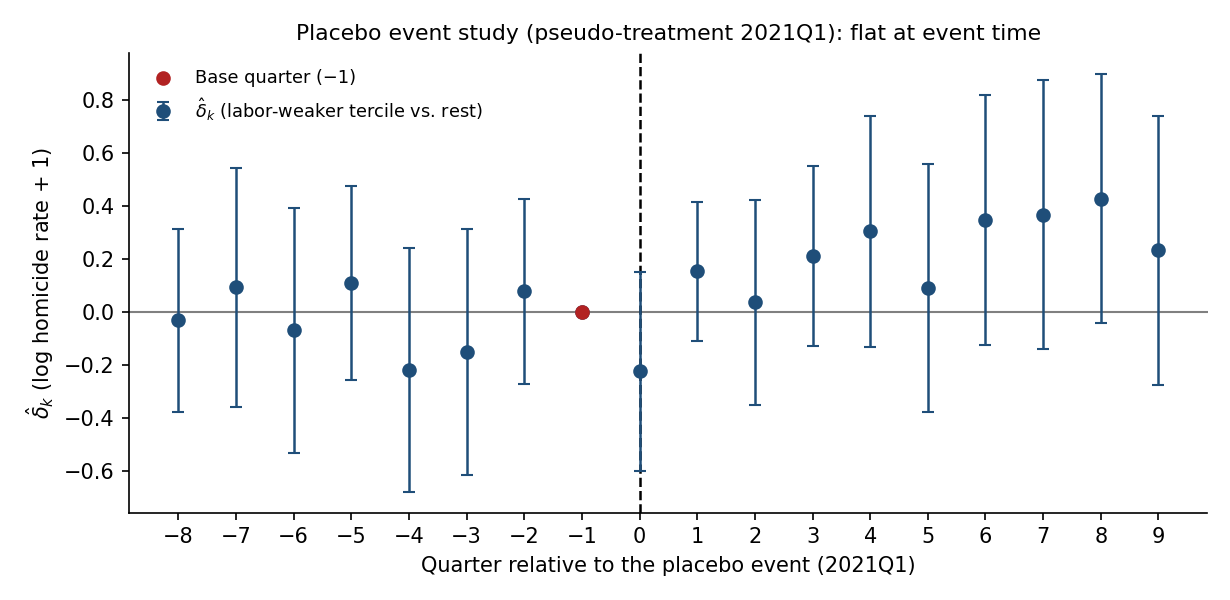}
  \caption{Placebo event study with pseudo-treatment assigned to 2021Q1: coefficients are flat at the event time; the late upturn coincides with 2023Q1, the actual onset of the escalation.}
  \label{fig:placebo}
\end{figure}

The placebo design supports the credibility of the machinery (Figure~\ref{fig:placebo}): with a pseudo-treatment assigned to 2021Q1 (two of the four episodes had not yet begun, so the placebo window covers months with no treatment to mimic), the estimated coefficients are flat at the event time ($-$0.22 at $k = 0$, statistically indistinguishable from zero), none of the 18 reported coefficients is significant, and the late upturn observed inside the placebo window coincides with 2023Q1, the actual onset of the escalation. The placebo thus detects the real wave where it occurs in the data and shows no spurious response at the pseudo-event, which is the pattern expected from a correctly specified estimator -- while, per Roth (2022), we refrain from treating the flat placebo as a validation of parallel trends.

\subsection{Synthetic control: Esmeraldas}

\begin{figure}[htbp]
  \centering
  \includegraphics[width=0.95\textwidth]{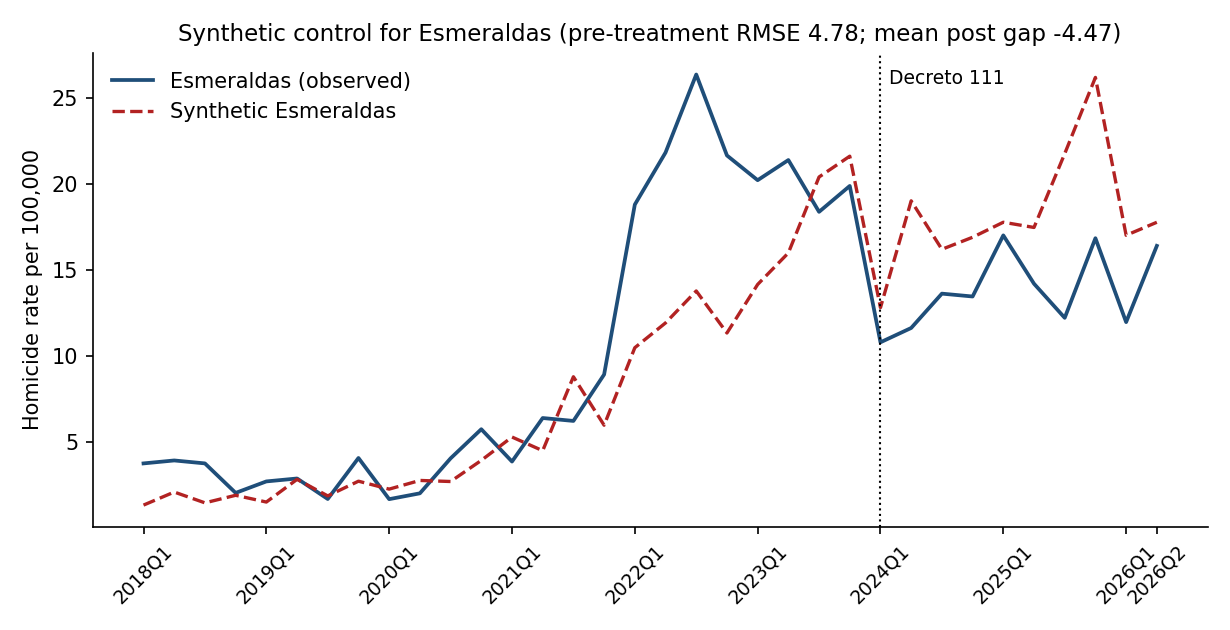}
  \caption{Synthetic control for Esmeraldas: observed vs.\ synthetic series (pre-treatment RMSE 4.78; mean post-treatment gap $-$4.47 per 100,000). Donor weights: Ca\~nar 0.48, Los R\'ios 0.34, El Oro 0.17, Guayas 0.01.}
  \label{fig:scm}
\end{figure}

The synthetic control for Esmeraldas achieves a pre-treatment root mean squared error (RMSE) of 4.78 homicides per 100,000 (Figure~\ref{fig:scm}) against its synthetic counterpart built from the other 23 provinces. Over the post-2024 window (2024Q1--2026Q2), Esmeraldas' observed homicide rate lies below its counterfactual in every quarter, by an average of $-$4.47 per 100,000 (from $-$0.76 in 2025Q1 to $-$9.54 in 2025Q3). When each of the other 23 provinces is treated fictitiously, Esmeraldas has the most negative mean gap of the 24 units (placebo gaps range from $-$4.47 to +9.60), which corresponds to a one-sided placebo p-value of 1/24 $\approx$ 0.04 and a two-sided p-value of 0.21. With 24 units the minimum achievable placebo p-value is approximately 1/24 and small provinces are volatile, so the result remains a descriptive case-study datum, not evidence that any post-2024 intervention reduced homicides in Esmeraldas (Abadie et al., 2010, 2015).

\subsection{Spatial dependence and cross-province spillovers}

\begin{figure}[htbp]
  \centering
  \includegraphics[width=\textwidth]{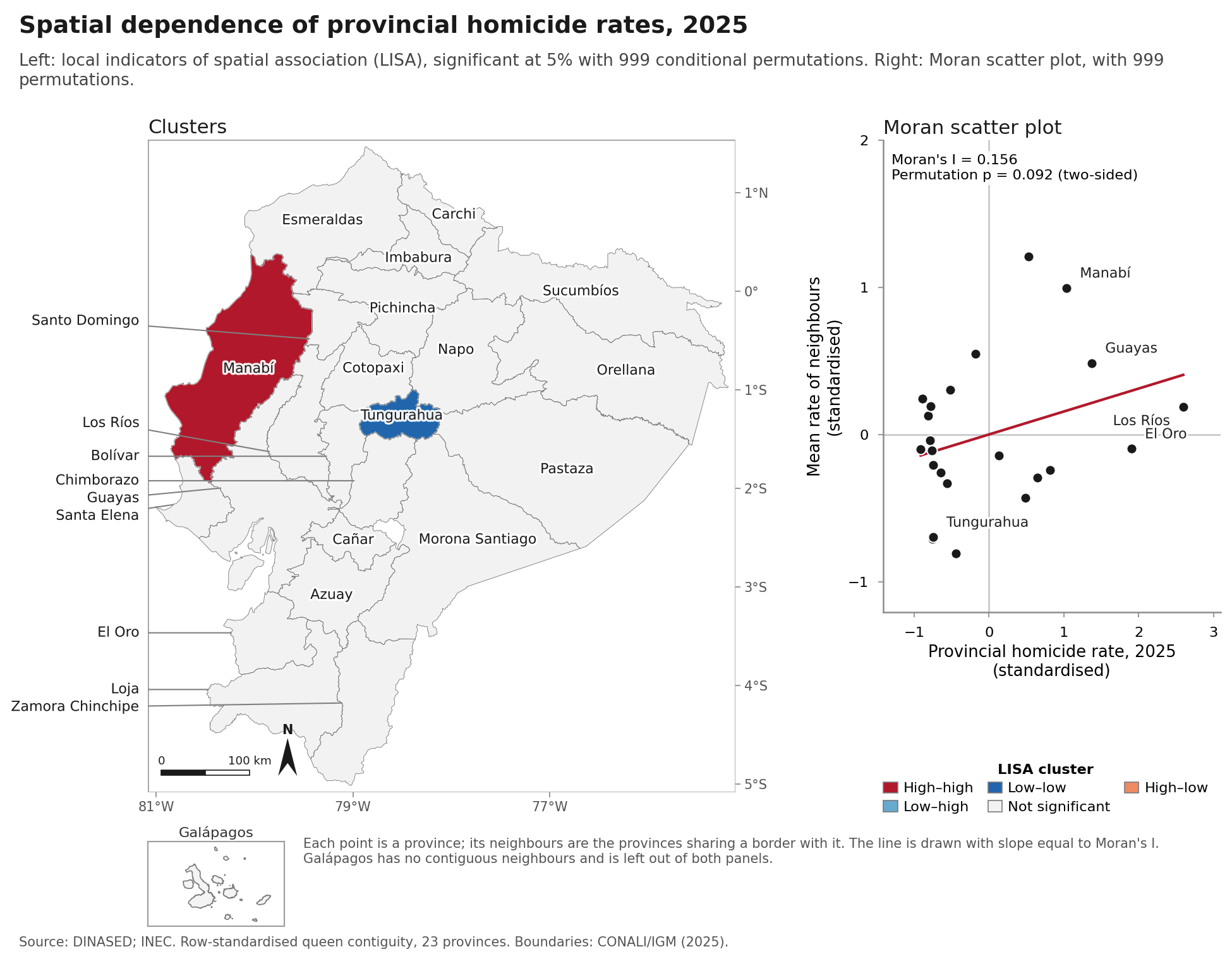}
  \caption{Spatial dependence of provincial homicide rates, 2025. Left: clusters of local indicators of spatial association at the 5\% level. Right: Moran scatter plot; the slope of the line is Moran's $I$. Source: DINASED; INEC; CONALI/IGM boundaries.}
  \label{fig:lisa}
\end{figure}

Assumption 3 rules out cross-province interference, so it matters whether violence spills across boundaries. Table~\ref{tab:moran} reports Moran's $I$ of provincial homicide rates (Appendix~\ref{ap:espacial}) for each year, and Figure~\ref{fig:lisa} maps the local indicators for 2025. Spatial autocorrelation is limited. The statistic is never significant at the 5\% level: it is close to its expected value under spatial randomness until 2022, rises to 0.17 in 2023 (permutation p = 0.071) and 0.16 in 2025 (p = 0.092) at the peak of the wave, and falls back to 0.08 in 2026. In 2025 only two provinces belong to significant clusters: Manab\'i is a hot spot (High--High, local $I$ 1.035, p = 0.010) and Tungurahua a cold spot (Low--Low, local $I$ 0.520, p = 0.045). Guayas, the epicentre, has a rate far above its neighbours' average and pulls the statistic upward without forming a cluster.

Two implications follow. First, spillovers large enough to bias the difference-in-differences estimates appear unlikely, although the statistics exclude Gal\'apagos, which has no contiguous neighbours, and they describe rates rather than the mobility of offenders. Second, the geography is informative about the nature of the wave: a process rooted in local labor markets would tend to be spatially smooth, whereas what the maps show is a port-centred epicentre without significant diffusion to neighbouring provinces.

\begin{table}[htbp]
  \centering
  \small
  \caption{Spatial autocorrelation of provincial homicide rates: Moran's $I$ by year.}
  \label{tab:moran}
  \begin{tabular}{lccccccccc}
    \toprule
    Year & 2018 & 2019 & 2020 & 2021 & 2022 & 2023 & 2024 & 2025 & 2026$^{a}$ \\
    \midrule
    Moran's $I$ & 0.003 & $-$0.143 & $-$0.035 & 0.055 & 0.055 & 0.168 & 0.087 & 0.156 & 0.078 \\
    Permutation $p$ & 0.674 & 0.452 & 0.931 & 0.405 & 0.403 & 0.071 & 0.285 & 0.092 & 0.291 \\
    \bottomrule
  \end{tabular}
  \par\vspace{3pt}\noindent\small\textit{Note.}Row-standardised queen-contiguity matrix over the 23 contiguous provinces; expected value under spatial randomness $-1/22 = -0.045$. $^{a}$January--August, annualised. Source: DINASED; INEC; authors' calculations with 999 permutations.
  
\end{table}

\subsection{Cross-sectional associations: descriptive background}

\begin{figure}[htbp]
  \centering
  \includegraphics[width=0.98\textwidth]{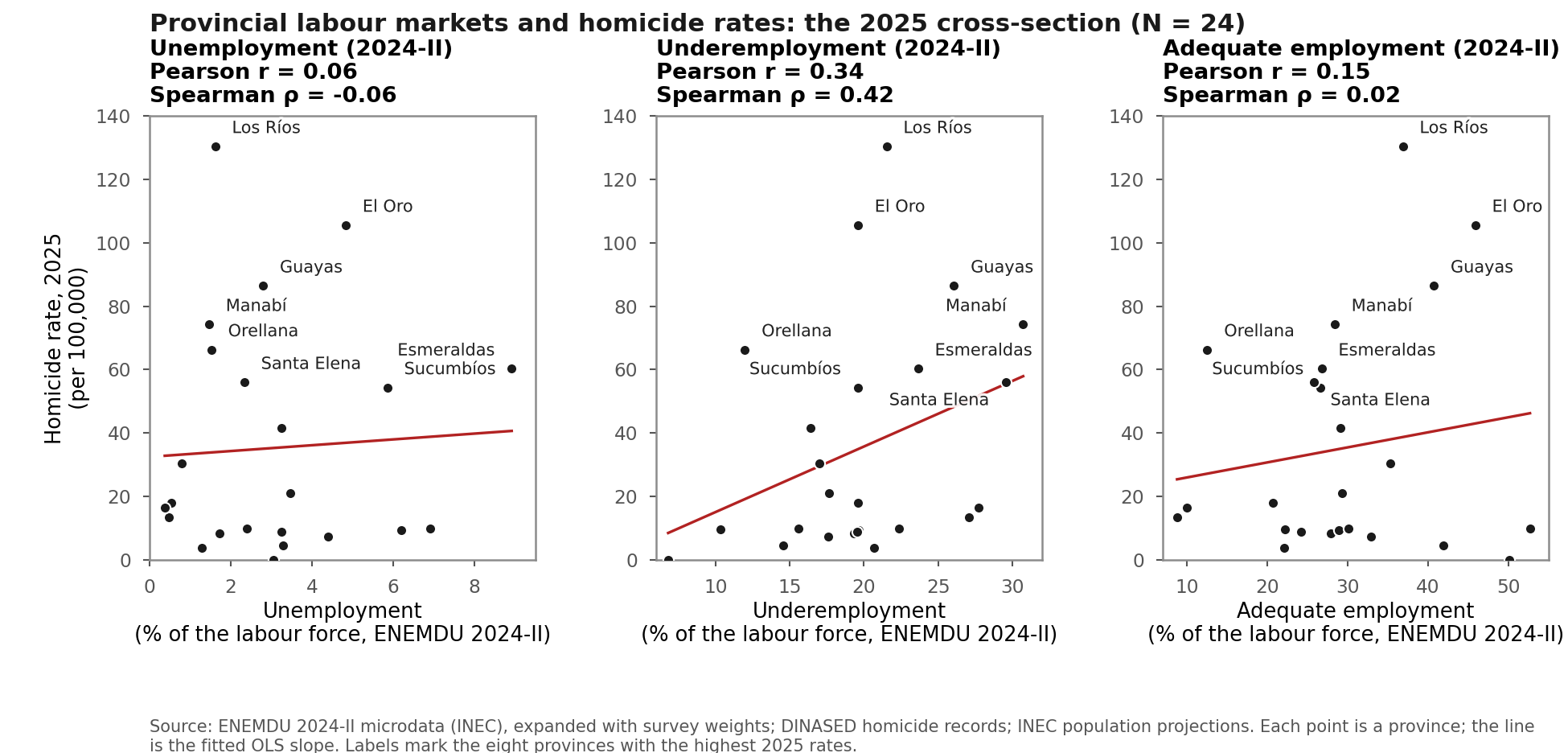}
  \caption{Provincial labor markets (ENEMDU 2024-II) and 2025 homicide rates: cross-section scatterplots with Pearson and Spearman correlations (N = 24).}
  \label{fig:correlaciones}
\end{figure}

The raw association between provincial labor conditions and homicides is positive but weak (Figure~\ref{fig:correlaciones}). Across the three labor indicators, Pearson correlations with provincial homicides do not exceed 0.34 in the 2024 and 2025 cross-sections; the strongest is between underemployment and 2025 homicide rates (r = 0.34; Spearman $\rho$ = 0.42), while unemployment is essentially uncorrelated with homicides in 2025 (r = 0.06, $\rho$ = $-$0.06). The partial 2026 cross-section looks the same: underemployment and the January--August 2026 homicide rate correlate at r = 0.33 ($\rho$ = 0.40). These magnitudes are consistent with the international pattern documented in meta-analytic and cross-country work: positive but modest associations between labor precariousness and violence, driven more by property crime than by homicide (Chiricos, 1987; Fajnzylber et al., 2002a). They are also what a confounded cross-section would look like: Guayas concentrates cocaine transit infrastructure, organized crime presence, and high underemployment simultaneously, so the raw correlation cannot be read causally.

Table~\ref{tab:regresiones} reports the corresponding regressions. Because provincial labor indicators with adequate sample sizes exist for a single ENEMDU cross-section (2024-II), these are cross-sectional OLS regressions of the log provincial homicide rate on the labor indicators, with regional dummies (Costa, Sierra, Oriente, Gal\'apagos) and heteroskedasticity-robust standard errors (N = 24; with one observation per province, province-clustered standard errors are numerically identical). The coefficient on the provincial unemployment rate is +0.08 (p $\approx$ 0.39) and the coefficient on the underemployment rate is $-$0.04 (p $\approx$ 0.47) for the 2024 outcome; neither is statistically significant, and their 95\% confidence intervals include zero and effects of either sign. Adding adequate employment leaves the picture unchanged (Panel B), and using 2025 homicide rates as the outcome yields even smaller coefficients (Panel C). Panel D reports a pooled OLS regression of the homicide rate in levels on the labor indicators over the quarterly panel, with regional and quarter dummies and standard errors clustered by province (N = 816). Its point estimates are larger -- +0.39 homicides per 100,000 per percentage point of unemployment (p $\approx$ 0.08) and $-$0.10 for underemployment (p $\approx$ 0.43) -- but remain statistically insignificant at the 5\% level and are imprecise: the 95\% confidence interval for unemployment runs from $-$0.04 to +0.83. Excluding Guayas leaves this estimate unchanged (+0.40, p $\approx$ 0.07).

\begin{table}[htbp]
  \centering
  \small
  \caption{Association between provincial labor indicators and homicide rates. Panels A--C: cross-sectional OLS, outcome log(homicide rate + 1), N = 24 provinces, regional dummies, heteroskedasticity-robust standard errors. Panel D: pooled OLS on the province--quarter panel in levels, N = 816, regional and quarter dummies, standard errors clustered by province.}
  \label{tab:regresiones}
  \begin{tabular}{lcccc}
    \toprule
    & Coef. & SE & p-value & 95\% CI \\
    \midrule
    \multicolumn{5}{l}{\textit{Panel A. Outcome: log(homicide rate 2024 + 1); unemployment and underemployment entered jointly}} \\
    Unemployment rate & +0.081 & 0.095 & 0.394 & [$-$0.105, +0.268] \\
    Underemployment rate & $-$0.036 & 0.050 & 0.471 & [$-$0.134, +0.062] \\
    \midrule
    \multicolumn{5}{l}{\textit{Panel B. Outcome: log(homicide rate 2024 + 1); adding adequate employment}} \\
    Unemployment rate & +0.080 & 0.093 & 0.387 & [$-$0.102, +0.262] \\
    Underemployment rate & $-$0.036 & 0.061 & 0.559 & [$-$0.155, +0.084] \\
    Adequate employment rate & +0.001 & 0.023 & 0.984 & [$-$0.045, +0.046] \\
    \midrule
    \multicolumn{5}{l}{\textit{Panel C. Outcome: log(homicide rate 2025 + 1); unemployment and underemployment entered jointly}} \\
    Unemployment rate & +0.034 & 0.060 & 0.568 & [$-$0.083, +0.152] \\
    Underemployment rate & $-$0.008 & 0.036 & 0.823 & [$-$0.079, +0.063] \\
    \midrule
    \multicolumn{5}{l}{\textit{Panel D. Pooled province--quarter panel, outcome: homicide rate (per 100,000), N = 816}} \\
    Unemployment rate & +0.394 & 0.223 & 0.078 & [$-$0.044, +0.831] \\
    Underemployment rate & $-$0.097 & 0.123 & 0.431 & [$-$0.339, +0.145] \\
    Adequate employment rate & +0.059 & 0.052 & 0.250 & [$-$0.042, +0.160] \\
    \bottomrule
  \end{tabular}
  \par\vspace{3pt}\noindent\small\textit{Note.}Labor indicators from ENEMDU 2024-II (provincial, time-invariant). All panels include regional dummies (Costa, Sierra, Oriente, Gal\'apagos). In Panel D each labor indicator enters a separate regression and coefficients are expressed in homicides per 100,000 per percentage point of the labor rate; when the three indicators enter jointly, the unemployment coefficient is +0.367 (SE 0.252, p = 0.146) and the underemployment coefficient $-$0.058 (SE 0.142, p = 0.685). Computed with statsmodels from the official sources described in Section~2 (authors' calculations).
  
\end{table}

\subsection{Robustness to the labor cross-section: ENEMDU May 2026}

Because INEC's most recent microdata release is the May 2026 monthly ENEMDU, we recompute the three provincial labor rates from that file (27,369 interviewed persons) with the same definitions and expansion factors. The national aggregates reproduce the official tabulation exactly (unemployment 3.06\%, underemployment 18.32\%, adequate employment 36.60\%), which validates the coding. Provincial rates, however, rest on small samples -- 16 of the 24 provinces contain fewer than 30 unemployed respondents -- so they serve only as a robustness check. The cross-sectional conclusion is unchanged: no coefficient is statistically significant, and the point estimates are not stable across survey periods. In separate regressions with regional dummies, the coefficients on unemployment and underemployment against 2025 homicide rates are $-$0.022 (SE 0.051, p = 0.67) and +0.021 (SE 0.014, p = 0.13), respectively, against +0.034 and $-$0.008 with the 2024-II cross-section; the corresponding Pearson correlations are $-$0.06 and 0.38. Against January--August 2026 homicide rates the coefficients are +0.016 (p = 0.74) and +0.014 (p = 0.32). Whatever association exists is too weak, and too dependent on the survey period, to support a labor-market reading of the homicide wave.

\subsection{External validation}

The primary source was contrasted with the independent OECO bulletin for S1-2025: 4,619 homicides (OECO) versus 4,659 in the official dataset, a difference of approximately 0.9\% attributable to recording cut-offs. The close agreement increases confidence that the series is not dominated by reporting artifacts, while the residual discrepancy illustrates the need for routine cross-validation of administrative sources (Esca\~no et al., 2026). The national character of the wave also survives the exclusion of its epicenter: excluding Guayas, homicides grew 34.7\% in 2025 relative to 2024, although the partial decline of January--August 2026 is, as shown in Section 2, concentrated in that province.

\subsection{Summary of results}

In sum: (i) El Ni\~no episodes are associated with small and statistically fragile increases in homicide rates in agriculture-dependent provinces (0.036 log points; 95\% CI 0.003 to 0.070; wild cluster bootstrap p = 0.040; not significant without the 2026 onset months); (ii) the effect is an order of magnitude too small to account for the wave, and its geography is not that of the wave; (iii) the event study around Decreto 111 detects no significant differential change, also when El Ni\~no exposure is controlled for, and the placebo is flat at the pseudo-event; (iv) the synthetic control for Esmeraldas is suggestive but not conclusive; and (v) cross-sectional associations between labor indicators and homicides are weak and unstable across survey periods. None of these results supports a causal role of aggregate labor market conditions in the escalation, which aligns with the international evidence that homicide spikes in the region are driven by organized crime, illicit markets, and state capacity rather than by unemployment (Dell, 2015; Castillo et al., 2020; Lessing, 2021; Fajnzylber et al., 2002a).

\section{Discussion and policy implications}
\subsection{What the international evidence says, and how our results fit}

The weak association between labor market conditions and homicides documented in Section 4 is the modal finding of this literature, not an anomaly. In developed countries, unemployment effects are robust for property crime and small or null for homicide: meta-analytic evidence across 63 aggregate U.S. studies finds stronger unemployment effects on property than on violent crime (Chiricos, 1987); U.S. state panels associate a one percentage point change in unemployment with a one to four percent change in crime rates (Raphael \& Winter-Ebmer, 2001); Swedish data show unemployment raising thefts but not homicides (Edmark, 2005); low wages raise property crime without effects on violence (Machin \& Meghir, 2004); youth unemployment raises robberies in France (Foug\`ere et al., 2009); and the wages of unskilled young men matter more than the unemployment rate in U.S. counties (Gould et al., 2002). Reviews conclude that labor incentives operate mainly on property crime (Draca \& Machin, 2015), and that labor market improvement did not drive the U.S. crime decline of the 1990s (Levitt, 2004).

For developing countries the evidence is more mixed but equally instructive. Cross-country panels including Latin America find income inequality and economic growth to be robust determinants of violent crime rates (Fajnzylber et al., 2002a), with income inequality -- rather than poverty -- the robust determinant of violent crime and strong persistence of crime levels (Fajnzylber et al., 2002b). Quasi-experimental work finds that Brazilian regions more exposed to trade liberalization experienced slow employment adjustment and temporary increases in homicides (Dix-Carneiro et al., 2018), and that job loss raises crime, including violent crime, with unemployment insurance mitigating it substantially (Britto et al., 2022). Development reduces crime through higher opportunity costs and stronger state deterrence capacity (Soares, 2004). Yet the region's homicide spikes are consistently attributed to illegal markets and armed-group dynamics rather than aggregate unemployment: kingpin decapitation fragmented cartels and raised violence in Mexico (Calder\'on et al., 2015); cocaine supply shocks transmit violence across countries (Castillo et al., 2020); drug violence spreads spatially toward weakly institutionalized municipalities (Osorio, 2015); coffee price collapses -- which reduce licit income -- intensify conflict in Colombia (Dube \& Vargas, 2013); coca cultivation finances armed groups while generating only modest economic gains in rural areas (Angrist \& Kugler, 2008); and criminal groups use violence strategically against the state (Lessing, 2015) while providing order and protection that can keep violence low until state crackdowns break it (Lessing, 2021). Gangs' territorial control directly distorts local labor markets: residents of gang-dominated territories in El Salvador have roughly USD 350 less monthly household income (Melnikov et al., 2025); childhood exposure to illegal labor markets raises the probability of adult criminal careers (Sviatschi, 2022a); and maras evolved from street gangs to transnational protection rackets (Cruz, 2010).

Our results fit the literature precisely where it is most informative. Ecuador's labor profile -- low unemployment, high underemployment, low adequate employment -- is the profile in which labor effects operate through the quality of licit alternatives rather than the unemployment rate (Fajnzylber et al., 2002a; Britto et al., 2022). The weak cross-sectional correlation (r $\leq$ 0.38 across survey periods, with point estimates whose sign depends on the survey round) and the insignificant coefficients are what the literature predicts for homicides driven by organized crime, and the timing evidence -- escalation from 2021, record levels before the 2024 decrees, flat event study -- points to the channels emphasized regionally: illicit markets, armed-group fragmentation, and state capacity. The partial data for 2026 point in the same direction: the 6.4\% year-on-year decline recorded in the first eight months of 2026 is concentrated in Guayas, the province that hosts the country's main port, while the remaining provinces remain at or above their 2025 levels -- a geography that mirrors the port-centered pattern of the escalation rather than any change in national labor conditions. Reverse causality also runs the opposite way: crime destroys employment and investment, with a documented macroeconomic impact in Ecuador (IMF, 2024), so any simple reading of labor--homicide correlations is doubly ambiguous. Ecuador-specific research remains scarce but is growing: Andrade De Santiago et al. (2021) evaluate national security policies with synthetic control methods and their effects on homicides; Escobar-Jim\'enes (2024) analyzes narcotrafficking and the socioeconomic factors associated with violence in Ecuador; and Cahue\~nas \& Idrovo (2024) examine the declaration of internal armed conflict that this paper takes as a policy event. None of these studies estimates the effect of labor-market conditions on homicide, the descriptive gap this paper begins to fill.

The El Ni\~no estimates add a quasi-experimental data point to the literature on climate and conflict. That literature links higher temperatures and extreme rainfall to more conflict and interpersonal violence, with income shocks among the proposed channels (Miguel et al., 2004; Hsiang et al., 2013; Dell et al., 2014; Burke, Hsiang \& Miguel, 2015; Mach et al., 2019), and finds that commodity-price shocks that reduce rural labor income intensify conflict (Dube \& Vargas, 2013). That evidence is not one-sided, however: exploiting variation in the geographic timing of harvests, Ubilava (2026) finds that El Ni\~no shocks reduce post-harvest violence in agriculturally exposed regions -- the opposite sign to the association estimated here -- a reminder that the evidence on El Ni\~no, agriculture, and violence does not point in a single direction. In Ecuador the corresponding association is positive but small and fragile -- 0.036 in $\log(1+h)$ units (SE 0.016, 95\% CI 0.003 to 0.070; cluster-t $p = 0.036$; wild cluster bootstrap $p = 0.040$) in the base panel specification -- and it cannot be separated from other channels that could link El Ni\~no to violence, such as changes in outdoor activity, displacement, or the operation of police and registry offices. The implication for measurement is direct. The strong episode underway since May 2026 -- the Oceanic Ni\~no Index reached +2.73~$^{\circ}$C by October 2026, the highest value of our period, and a national red alert has been in force since 29 August 2026 -- coincides with the closing months of 2026. Those months are not yet in our data. When they are released, a year-on-year comparison that ignores the episode will attribute to policy, or to the trend of organized crime, whatever part of the change coincides with the episode -- in either direction, including possible disruptions in the recording of crimes.

\subsection{Policy implications with explicit evidence labels}

The following recommendations translate the findings into actions for senior officials (Presidency, Ministry of the Interior, Ministry of Labor, National Planning Secretariat), with explicit evidence labels; none claims a causal effect for any policy that has not been evaluated, and institutionalizing that standard is itself the core recommendation. No indexed impact evaluation measures the effect of labor programs on homicides in Ecuador; for security programs, the closest indexed antecedent is the synthetic-control evaluation cited above (Andrade De Santiago et al., 2021).

\textit{(i) Data infrastructure: make causal evaluation possible. [Evidence: high.]} The binding constraint on every causal question in this paper is the absence of a quarterly provincial labor panel: only one ENEMDU quarterly cross-section with adequate provincial sample sizes (2024-II) is available, and the monthly microdata released since 2026 are too thin for provincial inference (16 of 24 provinces have fewer than 30 unemployed respondents in May 2026), which makes it impossible to separate labor effects on crime from the reverse channel (IMF, 2024) or to build credible counterfactuals. The highest-return investments are: publishing ENEMDU with provincial representativeness and quarterly periodicity (chained series from 2018); consolidating interoperable administrative records (police, prosecution, sentencing, prisons, IESS affiliation, transfer beneficiaries) with stable definitions, since definition changes and under-registration undermine causal attribution (Esca\~no et al., 2026); publishing homicide statistics at canton and weekly disaggregation; and creating a technical evidence unit for security with a mandate to evaluate exceptional-regime interventions and publish results regardless of sign. With 24 provinces, few-cluster inference methods are required (Bertrand et al., 2004; MacKinnon \& Webb, 2017), and pre-tests of parallel trends do not validate designs (Roth, 2022).

\textit{(ii) Security policy: prioritize focused policing and state presence in high-lethality territories; avoid generalized mano dura. [Evidence: high for focalization; high against generalized mano dura.]} Focused police presence has real but modest and local deterrent effects: doubled patrols in Minneapolis hot spots reduced crime calls by 6--13\% (Sherman \& Weisburd, 1995); fixed police posts in Buenos Aires cut car theft by roughly 75\% on protected blocks, with no appreciable spillover a block or two away (Di Tella \& Schargrodsky, 2004); meta-analytic evidence confirms small but significant hot-spots effects (Braga et al., 2014); and police elasticity estimates in U.S. cities are negative (Chalfin \& McCrary, 2018; Evans \& Owens, 2007; Klick \& Tabarrok, 2005). The most direct warning for Ecuador is the largest Latin American policing RCT: doubling patrols on 1,919 streets in Bogot\'a produced no significant crime reductions and displacement to neighboring streets, with confidence intervals ruling out total reductions above 2\% (Blattman et al., 2021). Generalized mano dura, by contrast, was ineffective or counterproductive in Central America (J\"utersonke et al., 2009; Wolf, 2012): national time-series evidence for El Salvador (2003--2022) shows mano dura phases with approximately 54\% more monthly homicides than truce phases, with about 17,767 homicides attributable to the repressive period (Esca\~no et al., 2026); unconditional truce negotiations made violence a bargaining asset (Jones \& Lloyd, 2024); and leadership decapitation without territorial consolidation fragments groups and escalates violence (Calder\'on et al., 2015). In favelas with consolidated criminal governance, police presence without legitimacy produces lethal violence (Magaloni et al., 2020), and the long-run objective is rebuilding the state's monopoly of violence with clear rules and accountability (Acemoglu et al., 2013). Concrete actions: define the country's top lethality hot spots with problem-oriented patrol and quarterly targets for robbery, extortion, and homicide; accompany the exceptional response with a territorial-consolidation plan and civilian oversight; monitor displacement toward neighboring provinces (Osorio, 2015; Blattman et al., 2021); and pair policing with municipal services. Our event study neither supports nor refutes the decrees' effect; no claim about the exceptional regime can be made from these data.

\textit{(iii) Labor and prevention policy: expand youth employment programs and conditional cash transfers in high-lethality cantons, with evaluation built in and with labor-insertion targets -- not homicide targets. [Evidence: high for labor effects; low-to-medium for effects on homicides.]} The best-evidenced regional youth training programs -- J\'ovenes en Acci\'on in Colombia (Attanasio et al., 2011) and Juventud y Empleo in the Dominican Republic (Card et al., 2011; Ibarrar\'an et al., 2019) -- show real but moderate labor effects (+19.6\% income and +6.8 percentage points of formal salaried employment among women in J\'ovenes en Acci\'on), and none measures homicides; the Liberia experiment with high-risk men reduced hours in illicit activities without measuring homicides (Blattman \& Annan, 2016). There is no indexed evidence that youth employment reduces homicides in organized-crime settings; promising it would overstate what science can support. What does have support: conditional cash transfers are the social policy with the strongest causal evidence on crime in the region -- Bolsa Fam\'ilia coverage reduced urban crime in S\~ao Paulo through income and peer effects (Chioda et al., 2016) -- making the Bono de Desarrollo Humano the natural candidate for an evaluation replicating that design; licit-income shocks raise conflict and recruitment in developing countries (Dube \& Vargas, 2013), and evaluations of trade shocks in Brazil document slow employment adjustment with temporary homicide increases (Dix-Carneiro et al., 2018); and protecting youth in gang-controlled territories -- keeping them in school and in licit work -- is the most direct route to preventing recruitment (Melnikov et al., 2025; Sviatschi, 2022a; Cruz, 2010). Concrete actions: scale training-plus-insertion programs for 18--29-year-olds in the highest-lethality cantons with a capital component and accompaniment (Blattman \& Annan, 2016), with randomized or quasi-experimental evaluation from design; have the Planning Secretariat evaluate the BDH's effect on crime in high-coverage cantons following Chioda et al. (2016); design school-based recruitment-prevention programs without stigmatizing neighborhoods (Wolf, 2012); and report formal-insertion and school-retention targets, never homicide reductions attributed to these programs.

\textit{(iv) Institutionalize impact evaluation of security interventions. [Evidence: high.]} The exceptional-regime decrees should be evaluated with the methods validated in this project -- event study with province-and-period fixed effects and wild cluster bootstrap inference (Bertrand et al., 2004; MacKinnon \& Webb, 2017), Goodman-Bacon decomposition and Sun--Abraham estimates as diagnostics, with the recent methodological guidance on staggered and continuous-treatment designs (Goodman-Bacon, 2021; Sun \& Abraham, 2021; Baker et al., 2026; Callaway, Goodman-Bacon \& Sant'Anna, 2026), synthetic control with placebo inference (Abadie et al., 2010), sensitivity of event-study estimates to violations of parallel trends (Rambachan \& Roth, 2023), and cautious reading of pre-tests, which do not validate designs (Roth, 2022) -- with mandatory publication of results regardless of sign. Management-by-results with inter-institutional coordination, as documented for Pernambuco's Pact for Life (Ratton et al., 2014), and the regional prevention menus synthesized by the IDB and the World Bank (Jaitman, 2017; Chioda, 2017) offer the best-supported governance models. Institutional rule: every new security or employment intervention should present an ex-ante evaluation design (expected outcome, comparator, required data) together with its decree or regulation, and the legislature should require this for approving exceptional regimes and security budgets.

\subsection{What cannot be concluded}

Three statements must remain explicit. First, this paper finds no evidence either way on the exceptional regime: a null event study with a single national treatment date cannot estimate the decrees' effect. Second, the labor market results are associations; they neither prove that employment programs would fail to reduce violence nor support claims that they would. Third, the synthetic control for Esmeraldas is a descriptive case-study datum (minimum placebo p $\approx$ 1/24), not an evaluation of any intervention. Policy discourse should follow a golden rule: present findings with their limits, cite evaluations when they exist, and distinguish what is known, what is suspected, and what is unknown.

\section{Conclusion}
This paper provides the first systematic, reproducible description of Ecuador's homicide wave at the provincial level using exclusively official data, and a transparent assessment of the labor market channel invoked in public debate. Between 2018 and 2025, intentional homicides rose from 996 to 9,283 -- a rate of approximately 51 per 100,000 -- and 5,676 in January--August 2026, 6.4\% fewer than in the same months of 2025 -- a decline concentrated in Guayas. The wave accelerated from 2021 (2,495) through 2023 (8,247), is national in scope despite Guayas' 44.2\% share of accumulated homicides, and preceded the "internal armed conflict" decrees of 2024--2026. Treating El Ni\~no episodes as exogenous shocks to agricultural income yields estimates consistent with a small and statistically fragile rise in homicides in agriculture-dependent provinces (0.036 log points, SE 0.016, 95\% confidence interval 0.003 to 0.070; Poisson estimate 0.056 with SE 0.029; p = 0.156 without the onset months of 2026), an effect an order of magnitude too small to account for the wave. Its point estimates are larger for rural incidents (0.074, p = 0.003) and young male victims (0.072, p = 0.074), but the stacked differences between groups are not statistically significant (all p $\geq$ 0.40); provincial rates show little spatial autocorrelation, so spillovers across provinces appear limited. Provincial labor conditions, measured from the most recent quarterly ENEMDU cross-section (2024-II: unemployment 3.48\%, underemployment 20.97\%, adequate employment 35.01\%), are weakly associated with homicides: Pearson correlations do not exceed 0.38, the Spearman correlation for underemployment in 2025 reaches 0.42, and regression coefficients are statistically insignificant in every specification (cross-section: $\beta$ = +0.08, p $\approx$ 0.39 for unemployment and $\beta$ = $-$0.04, p $\approx$ 0.47 for underemployment; pooled panel: $\beta$ = +0.39, p $\approx$ 0.08 for unemployment). The event study around Decreto 111 detects no significant differential change in homicides, with or without controls for El Ni\~no exposure; the placebo is flat at the pseudo-event; and the Esmeraldas synthetic control is suggestive only.

These results align with the international literature: unemployment predicts property crime, but homicide waves in Latin America are explained by illicit markets, armed-group fragmentation, and state capacity, not by aggregate unemployment (Chiricos, 1987; Dell, 2015; Castillo et al., 2020; Lessing, 2021). The implication is not that labor markets are irrelevant -- precariousness lowers the opportunity cost of illegal economies for young people, and gang territorial control lowers household income (Melnikov et al., 2025; Sviatschi, 2022a) -- but that the labor channel operates through the quality of licit alternatives, adjusts slowly, and cannot explain the timing or magnitude of the explosion.

The paper's central methodological lesson is that causal inference on the labor--crime nexus in Ecuador has to come from exogenous shocks rather than from labor indicators: a single ENEMDU cross-section absorbs the labor signal in province fixed effects, and the exogenous shock available, El Ni\~no, yields a small and fragile estimate; 24 provinces make conventional clustered inference fragile; and no credible instrument or eligibility threshold exists. These are design gaps, not omissions. A quarterly provincial ENEMDU panel since 2018, canton-level data, interoperable administrative records, and -- where treatment dates vary across provinces -- modern staggered estimators would transform the menu of identifiable questions, as would double/debiased machine learning on individual microdata.

The months ahead will also demand care in reading the data: with a strong El Ni\~no episode underway, the closing months of 2026 cannot be read as a continuation of the earlier trend without an explicit climate adjustment.

For policymakers, the findings argue for an evidence-based division of labor: focused policing and state presence in high-lethality territories with measurable targets and civilian oversight; evaluation of the Bono de Desarrollo Humano and youth employment programs with causal standards and labor-insertion rather than homicide targets; and a technical evidence unit empowered to evaluate the exceptional regime and publish results regardless of sign. None of these recommendations promises causal effects that the evidence cannot support; institutionalizing that honesty is the paper's most direct policy contribution.

Finally, the paper is an exercise in stated limitations: a bibliographic audit confirmed the existence of every cited source and corrected or qualified the attributions that could not be fully supported, every causal claim is explicitly withdrawn, and every policy recommendation is labeled by the strength of the evidence behind it. Ecuador is living through a public-health and governance emergency whose drivers lie primarily outside the labor market. Better data, better evaluation, and disciplined public discourse about what is known -- and what is not -- are the preconditions for a security policy that can be held accountable.

\section*{Use of generative AI tools}
The author conceived and authored the study and manuscript. Perplexity Pro and AutoClaw were used to assist in reviewing bibliographic sources. ChatGPT (Dot) was used to assist with preparing the arXiv submission. The author takes full responsibility for the scientific content, results, and conclusions.

\appendix

\section{The difference-in-differences estimator as a difference in exposure slopes}\label{ap:cerrada}

Consider a balanced panel of provinces $i = 1, \ldots, G$ and months $t = 1, \ldots, T$, with outcome $y_{it} = \log(1 + h_{it})$ and separable regressor $x_{it} = E_t s_i$, and the two-way fixed-effects regression
$$ y_{it} = \alpha_i + \lambda_t + \delta\, x_{it} + \varepsilon_{it}. $$

\textbf{Proposition 1.} For each month $t$, let
$$ b_t \;=\; \frac{\sum_{i=1}^{G} (s_i - \bar{s})\, y_{it}}{\sum_{i=1}^{G} (s_i - \bar{s})^2} $$
be the cross-sectional slope of the outcome on exposure in that month, and let $\bar{b}_1$ and $\bar{b}_0$ denote its unweighted averages over episode months ($E_t = 1$) and over the remaining months ($E_t = 0$). The ordinary least squares estimator of $\delta$ equals
$$ \hat{\delta} \;=\; \sum_{t=1}^{T} \omega_t\, b_t \;=\; \bar{b}_1 - \bar{b}_0, \qquad \omega_t = \frac{E_t - \bar{E}}{\sum_{\tau=1}^{T} (E_\tau - \bar{E})^2}. $$

\textit{Proof.} By the Frisch--Waugh--Lovell theorem, $\hat{\delta}$ is the coefficient of the OLS regression of the two-way demeaned outcome $\tilde{y}_{it} = y_{it} - \bar{y}_i - \bar{y}_t + \bar{y}$ on the two-way demeaned regressor $\tilde{x}_{it}$. Because $E_t$ and $s_i$ enter separably and the panel is balanced,
$$ \tilde{x}_{it} = E_t s_i - \frac{1}{G} \sum_{j} E_t s_j - \frac{1}{T} \sum_{\tau} E_\tau s_i + \frac{1}{GT} \sum_{j,\tau} E_\tau s_j = (E_t - \bar{E})(s_i - \bar{s}). $$
For the outcome, the cross-sectional sums of $\bar{y}_t$ and $\bar{y}$ against $(s_i - \bar{s})$ vanish, so
$$ \sum_{i} (s_i - \bar{s})\, \tilde{y}_{it} = \sum_{i} (s_i - \bar{s})\, (y_{it} - \bar{y}_i) = b_t \sum_{i} (s_i - \bar{s})^2 - c, \qquad c = \sum_{i} (s_i - \bar{s})\, \bar{y}_i, $$
where $c$ does not depend on $t$. Substituting both expressions into the OLS formula,
$$ \hat{\delta} = \frac{\sum_{i,t} \tilde{x}_{it} \tilde{y}_{it}}{\sum_{i,t} \tilde{x}_{it}^2} = \frac{\sum_{t} (E_t - \bar{E}) \big[ b_t \sum_i (s_i - \bar{s})^2 - c \big]}{\big[ \sum_{t} (E_t - \bar{E})^2 \big] \big[ \sum_{i} (s_i - \bar{s})^2 \big]} = \frac{\sum_{t} (E_t - \bar{E})\, b_t}{\sum_{t} (E_t - \bar{E})^2}, $$
because $\sum_t (E_t - \bar{E}) = 0$. With $n_1$ episode months and $n_0 = T - n_1$ others, $n_1 (1 - \bar{E}) = n_0 \bar{E}$, so the last expression is $\bar{b}_1 - \bar{b}_0$. \qquad$\square$

The proposition makes the source of identification explicit. The estimator is a difference-in-differences in slopes: it compares how much more exposed provinces' homicide rates exceed those of less exposed provinces during El Ni\~no episodes with the same gap in other months. Anything that moves the exposure--outcome gap for reasons unrelated to climate, such as differential provincial trends, policies concentrated in agricultural provinces or displacement, enters through $\bar{b}_0$ and biases $\hat{\delta}$; this is why the design is stress-tested with province-specific trends and province-by-calendar-month fixed effects. The weights $\omega_t$ are positive in episode months, with $\sum_{t: E_t = 1} \omega_t = 1$, and negative otherwise, with $\sum_{t: E_t = 0} \omega_t = -1$; with 31 episode months out of 104, each episode month has weight $1/31$ and each of the other months $-1/73$. The same algebra applies to the continuous treatment $\mathrm{ONI}_t s_i$, with $(\mathrm{ONI}_t - \overline{\mathrm{ONI}})$ in place of $(E_t - \bar{E})$. In the replication data the two expressions for $\hat{\delta}$ coincide to ten decimal places for both treatments, and the maximum absolute deviation of $\tilde{x}_{it}$ from $(E_t - \bar{E})(s_i - \bar{s})$ is $2.2 \times 10^{-16}$.

\section{Inference with few clusters: algorithms}\label{ap:inferencia}

Let $\tilde{x}_{it}$ be the demeaned regressor, $\hat{\varepsilon}_{it}$ the unrestricted residuals, $g(it)$ the province of observation $(i,t)$, $N = GT$ and $K$ the number of parameters including the absorbed fixed effects.

\textbf{Province-clustered variance.}
$$ \widehat{V}(\hat{\delta}) = \frac{\displaystyle\sum_{g=1}^{G} \Big( \sum_{(i,t):\, g(it) = g} \tilde{x}_{it} \hat{\varepsilon}_{it} \Big)^{2}}{\Big( \displaystyle\sum_{i,t} \tilde{x}_{it}^{2} \Big)^{2}} \;\cdot\; \frac{G}{G-1} \;\cdot\; \frac{N-1}{N-K}, $$
with $p$-values from a $t$ distribution with $G - 1 = 23$ degrees of freedom.

\textbf{Restricted wild cluster bootstrap.} Fit the model under the null $\delta = 0$ and retain its fitted values $\hat{y}_{it}^{0}$ and residuals $\hat{\varepsilon}_{it}^{0}$. For each of $B$ replications, draw one weight $w_g$ per province from the six-point distribution proposed by Webb (2023), $\{\pm\sqrt{3/2},\, \pm 1,\, \pm\sqrt{1/2}\}$, with probability $1/6$ each, construct $y_{it}^{*} = \hat{y}_{it}^{0} + w_{g(it)} \hat{\varepsilon}_{it}^{0}$, re-estimate the unrestricted model on $y^{*}$ and record the $t$ statistic $t_b^{*}$. The $p$-value is $B^{-1} \sum_{b} \mathbf{1}\big[ |t_b^{*}| \geq |\hat{t}| \big]$.

\textbf{Randomization inference.} For $m = 1, \ldots, M$, permute the exposure vector $(s_1, \ldots, s_G)$ across provinces and recompute the estimator $\hat{\delta}(\pi_m)$, keeping the treatment calendar fixed. The $p$-value is $M^{-1} \sum_m \mathbf{1}\big[ |\hat{\delta}(\pi_m)| \geq |\hat{\delta}| \big]$; with $M = 2000$ permutations the base specification yields a two-sided $p$-value of $0.0655$ and a one-sided $p$-value of $0.0325$. A complementary randomization keeps the province exposures $s_i$ fixed and rotates the episode calendar instead: the blocks of months that define the El Ni\~no episodes are rotated over the 104-month panel and $\hat{\delta}$ is recomputed for each rotation. Of the $103$ rotations, $9$ produce an estimate at least as large in absolute value as the observed one, for a two-sided $p$-value of $0.0962$. The two procedures disturb different ingredients -- permutation redistributes exposures across provinces for a fixed episode calendar, while calendar rotations preserve the exposures and redraw the episode timing -- and neither rejects the null at the 5\% level.

\textbf{Minimum detectable effect.} For a two-sided test of level $\alpha$ and power $1 - \beta$, the smallest effect the design can detect is $\mathrm{MDE} = (t_{1-\alpha/2,\,23} + t_{1-\beta,\,23})\, \mathrm{se}(\hat{\delta})$, where the critical values come from the same $t$ distribution with $G - 1 = 23$ degrees of freedom used for inference. For $\alpha = 0.05$ and power $0.80$ the factor is $t_{0.975,\,23} + t_{0.80,\,23} = 2.9262$, so $\mathrm{MDE} = 2.9262\, \mathrm{se}(\hat{\delta})$: $0.0474$ in the base specification ($\mathrm{se} = 0.0162$) and $0.0739$ with the sample that ends in April 2026 ($\mathrm{se} = 0.0252$).

\section{Spatial statistics}\label{ap:espacial}

Let $r_i$ be the homicide rate of province $i$, $z_i = r_i - \bar{r}$, and $W = (w_{ij})$ a row-standardised queen-contiguity matrix, with $w_{ij} = 1 / n_i$ if provinces $i$ and $j$ share a boundary and $n_i$ the number of neighbours of $i$. Moran's (1950) statistic of spatial autocorrelation is
$$ I = \frac{N}{S_0} \frac{\sum_{i} \sum_{j \neq i} w_{ij}\, z_i z_j}{\sum_{i} z_i^2}, \qquad S_0 = \sum_{i} \sum_{j \neq i} w_{ij}, $$
and under spatial randomness $\mathbb{E}[I] = -1/(N-1)$; we obtain $p$-values from 999 random permutations of $z$ across provinces. The local indicator of spatial association (Anselin, 1995) is
$$ I_i = z_i \sum_{j \neq i} w_{ij} z_j, $$
whose significance is assessed with 999 conditional permutations of the neighbours' values; a province with a high rate surrounded by high rates forms a hot spot (High--High), and the mirror case a cold spot (Low--Low).

\nocite{*}
\bibliographystyle{apalike}
\bibliography{references}

\end{document}